\documentclass[envcountsame,orivec]{llncs}
\usepackage[T1]{fontenc}
\usepackage{lmodern}
\usepackage{amsmath,amssymb,mathtools,booktabs,microtype}
\usepackage{xcolor}
\definecolor{ink}{RGB}{24,58,110}
\usepackage[colorlinks=true,allcolors=ink,bookmarksnumbered=true,pdfencoding=auto]{hyperref}
\usepackage{bookmark}
\bookmarksetup{depth=2,open,openlevel=1}
\spnewtheorem{numbereddefinition}{Definition}{\bfseries}{\rmfamily}
\renewenvironment{definition}{\numbereddefinition}{\endnumbereddefinition}
\newcommand{\F}{\mathbb F_p}
\newcommand{\CC}{\mathbb C}
\newcommand{\E}{\mathbb E}
\newcommand{\ind}{\mathbf 1}
\newcommand{\PP}{\mathcal P}
\newcommand{\ev}{\mathsf{ev}}
\newcommand{\SD}{\mathsf{SD}}
\newcommand{\ep}{\mathrm e_p}
\newcommand{\dd}{\mathrm d}
\newcommand{\ii}{\mathrm i}
\newcommand{\eps}{\varepsilon}
\newcommand{\abs}[1]{\left\lvert #1\right\rvert}
\newcommand{\norm}[1]{\left\lVert #1\right\rVert}

\newcommand{\Cdiff}{\mathcal D}
\newcommand{\titletext}{Shamir's Secret Sharing Is Locally Leakage Resilient at Any Positive Reconstruction Rate}

\begin{document}
\title{\titletext}
\author{Cheng Zhang\inst{1} \and Xin Wang\inst{1} \and Xiangliang Kong\inst{2}}
\authorrunning{C. Zhang, X. Wang and X. Kong}
\institute{Department of Mathematics, Soochow University, Suzhou 215006, China\\
\email{czhang0707@gmail.com}, \email{xinw@suda.edu.cn}
\and State Key Laboratory of Mathematical Sciences, Academy of Mathematics and Systems Science, Chinese Academy of Sciences, Beijing 100190, China\\
\email{xlkong@amss.ac.cn}}
\hypersetup{pdftitle={\titletext},pdfauthor={Cheng Zhang, Xin Wang, Xiangliang Kong}}
\maketitle
\pagestyle{plain}
\thispagestyle{plain}

\begin{abstract}
In Shamir's $(n,t)$-secret sharing scheme, any~$t$ shares can reconstruct the secret, while any fewer than~$t$ shares reveal no information about it. However, this security guarantee does not account for an adversary who obtains partial information from every share. Benhamouda et al.\ (CRYPTO 2018) conjectured that Shamir's scheme over prime fields is resilient to arbitrary 1-bit local leakage at any positive constant reconstruction rate.

In this paper, we prove this conjecture. For every fixed~$0<c\le1$ and all sufficiently large~$n$, we show that Shamir's scheme is~$\exp(-\Omega(n))$-resilient whenever~$t\ge cn$, for every prime~$p>n$ and any choice of distinct nonzero evaluation points. Moreover, for any two distinct secrets, the maximum statistical distance between their leakage distributions is~$(2/\pi)^t\exp(o(n))$. Our approach is based on approximating leakage functions
by linear combinations of polynomial phases. By exploiting the algebraic structure of Reed--Solomon codes, we establish a counting bound
for polynomial phase tuples via list recovery and an inverse theorem
for products of bounded functions.

\keywords{Shamir secret sharing \and Local leakage resilience \and Reed--Solomon codes \and List recovery}
\end{abstract}

\section{Introduction}

Threshold secret sharing, independently introduced by Shamir~\cite{shamir} and Blakley~\cite{blakley}, is a fundamental cryptographic primitive. In a threshold secret sharing scheme, any set of shares reaching the reconstruction threshold can recover the secret, whereas any smaller set reveals no information about it. However, this traditional security guarantee does not account for adversaries who obtain partial information from multiple shares. This motivates the study of leakage resilience in secret sharing schemes, particularly in Shamir's scheme, which is widely used in cryptographic applications.

\begin{table}[t]
\caption{Below-half threshold guarantees for arbitrary 1-bit local leakage.}
\label{tab:comparison}
\centering\footnotesize
\setlength{\tabcolsep}{1.5pt}
\renewcommand{\arraystretch}{1.17}
\newcommand{\tabcell}[1]{\raisebox{\dimexpr-.5\height+.5ex\relax}{\shortstack[l]{#1}}}
\begin{tabular*}{\linewidth}{@{\extracolsep{\fill}}llll@{}}
\toprule
Result & Threshold rate & Evaluation points & Field/party regime\\
\midrule
Sun--Wootters~\cite{sw} & $t/n>1/2-\delta$ & Arbitrary & Any prime~$p>n$\\
Nguyen~\cite{ng} & $t/n\ge 1/2-10^{-14}$ & Arbitrary & Any prime~$p>n$\\
\addlinespace[2pt]
\tabcell{Hwang et al.~\cite{hmsy}\\(quadratic)} & $1/3<t/n<1/2$ & Almost all tuples & \tabcell{$n=\lfloor\lambda^u\rfloor$,\\$0<u<1/2$}\\
\addlinespace[3pt]
\tabcell{Hwang et al.~\cite{hmsy}\\(higher-order)} & $1/\ell<t/n<1/2$ & Almost all tuples & \tabcell{$n=\lfloor\lambda^u\rfloor$,\\$0<u<1/\Theta_\ell$}\\
\addlinespace[2pt]
Zhang et al.~\cite{zwk} & $t/n\ge0.489$ & Arbitrary & Any prime~$p>n$\\
\midrule
\textbf{This work} & {\boldmath$t/n\ge c>0$} & \textbf{Arbitrary} & \textbf{Any prime~\boldmath$p>n$}\\
\bottomrule
\end{tabular*}
\end{table}

In practice, side-channel attacks may reveal partial information about stored secrets or intermediate computational values, for example, through measurements of execution time or power consumption~\cite{kocher96,kocher99}. Motivated by such attacks, Benhamouda, Degwekar, Ishai, and Rabin~\cite{bdir} formally introduced the notion of local leakage resilience for secret sharing schemes, while Goyal and Kumar~\cite{gk18} independently studied a related notion. In the local leakage model, an adversary chooses a function for each share and learns a bounded number of bits by applying that function to the share. Security requires that the joint leakage distributions corresponding to any two secrets have negligible statistical distance.

For Shamir's secret sharing scheme over prime fields, a central question is how small the reconstruction rate~$t/n$ can be while preserving security against arbitrary 1-bit local leakage. Benhamouda et al.~\cite{bdir} established an initial bound of~$0.907$, which was subsequently improved in a series of works~\cite{bdirj,maji22isit,maji}. Klein and Komargodski~\cite{klein} introduced a new Fourier-analytic approach, obtaining bounds of~$0.69$ for arbitrary 1-bit leakage and~$0.58$ for balanced leakage functions. Kasser~\cite{kasser} improved the former bound to~$0.668$. In our previous work~\cite{zwk56}, we further improved this bound to~$0.56$. These bounds hold under the respective field-size assumptions of the above works.

Despite these improvements, establishing resilience against arbitrary 1-bit local leakage below the reconstruction rate~$1/2$ remained a major challenge. Nguyen~\cite{ng24} established resilience at any positive constant reconstruction rate for almost all 1-bit local leakage functions over sufficiently large prime fields. For arbitrary 1-bit leakage functions, Sun and Wootters~\cite{sw} broke the half-barrier by exploiting connections to list decoding and list recovery of Reed--Solomon codes. Independently, Nguyen~\cite{ng} overcame this barrier by combining list recovery with higher-order Fourier analysis. Both works established resilience at a reconstruction rate strictly below~$1/2$, for every prime~$p>n$ and arbitrary evaluation points. By analyzing the support sizes and the biases of the leakage functions together, we subsequently obtained an explicit bound of~$0.489$ in~\cite{zwk}.

Hwang, Maji, Shkredov, and Ye~\cite{hmsy} established resilience against arbitrary 1-bit local leakage at any positive constant reconstruction rate for almost all choices of evaluation points, under additional restrictions on the field size. Table~\ref{tab:comparison} summarizes the bounds below one half. At arbitrarily small positive constant rates, Nguyen~\cite{ng24,ng} allows exceptions among the leakage functions, while Hwang et al.~\cite{hmsy} allow exceptions among the evaluation tuples. This brings us back to the conjecture of Benhamouda et al.~\cite{bdir,bdirj} for Shamir's scheme.

\begin{quote}
\itshape
Is Shamir's secret sharing scheme over prime fields resilient to arbitrary 1-bit local leakage at every positive constant reconstruction rate, for every choice of distinct nonzero evaluation points?
\end{quote}

\subsection{Our Contributions}

We answer the above question in the affirmative and determine the optimal exponent of the statistical distance. We first introduce some notation. Consider Shamir's $(n,t)$-secret sharing scheme over a prime field~$\F$ with~$p>n$. Fix distinct nonzero evaluation points~$\alpha_1,\ldots,\alpha_n$. To share a secret~$a\in\F$, the dealer chooses a uniformly random polynomial~$S_a$ of degree less than~$t$ subject to~$S_a(0)=a$. The $i$-th party receives~$X_i^{(a)}=S_a(\alpha_i)$.

A 1-bit local leakage function is a tuple~$\mathbf{f}=(f_1,\ldots,f_n)$ of functions~$f_i\colon\F\to\{0,1\}$. For~$\mathbf{x}\in\F^n$, write~$\mathbf{f}(\mathbf{x})=(f_1(x_1),\ldots,f_n(x_n))$. The adversary chooses all~$n$ functions jointly before the shares are sampled. The same~$\mathbf{f}$ is used for both secrets. We say that the scheme is~$\eps$-resilient if the statistical distance between~$\mathbf{f}(\mathbf{X}^{(a)})$ and~$\mathbf{f}(\mathbf{X}^{(b)})$ is at most~$\eps$ for all~$a,b$ and~$\mathbf{f}$.

\medskip\noindent
\textbf{Result 1 (Resilience at every positive constant rate).}
\emph{Fix~\mbox{$0<c\le1$}. For all sufficiently large~$n$, Shamir's $(n,t)$-secret sharing scheme with~\mbox{$t\ge cn$} is~$\exp(-\Omega(n))$-resilient to arbitrary 1-bit local leakage.}

How fast does the statistical distance decrease as the threshold increases? For two prescribed secrets~$a\ne b$, let~$\Delta_{a,b}$ denote the maximum statistical distance between~$\mathbf{f}(\mathbf{X}^{(a)})$ and~$\mathbf{f}(\mathbf{X}^{(b)})$ over all~$\mathbf{f}$. Let~$\Delta_{a,\mathbf{U}}$ denote the corresponding maximum when~$\mathbf{X}^{(b)}$ is replaced by a uniform vector~$\mathbf{U}\in\F^n$. In this comparison the leakage bits retain their individual distributions and become independent.

\medskip\noindent
\textbf{Result 2 (Optimal exponent).}
\emph{Under the assumptions of Result~1, for every pair of distinct secrets~$a,b\in\F$,}
\begin{equation*}
 \Delta_{a,b}=(2/\pi)^t\exp(o(n))\,,\qquad
 \Delta_{a,\mathbf{U}}=(2/\pi)^t\exp(o(n))\,.
\end{equation*}
\emph{Both estimates hold uniformly over the threshold~$t$, the prime~$p>n$, the evaluation points and the secrets.}

The constant~$2/\pi$ also appears in the analysis of additive secret sharing~\cite{maji22} and in the bounds of Hwang et al.~\cite{hmsy} for almost all evaluation tuples. Here the same leading exponent holds for every evaluation tuple and every prescribed pair of distinct secrets. It is already attained using any~$t$ shares. We refer to Theorem~\ref{thm:main} for the precise bounds.

\subsection{Main Techniques}

Despite the progress made in previous works, the algebraic structure of Reed--Solomon codes has yet to be fully exploited in the study of local leakage resilience. This led us to ask whether a deeper understanding of this structure could resolve the conjecture of Benhamouda et al. Our key idea is to extend the Fourier-analytic approach from linear characters to polynomial phases.

\paragraph{Expanding the joint leakage distribution.}
Fix a secret~$a$ and write the $i$-th share as~$a+\alpha_i X_i$, where~$\mathbf{X}$ is uniform on a Reed--Solomon code~$C$ of dimension~$t-1$. Absorbing the affine maps into the leakage functions and putting~$\mathbf{q}_i=(1-f_i,f_i)$, we have
\begin{equation*}
 2\SD(\mathbf{f}(\mathbf{X}),\mathbf{f}(\mathbf{U}))=\left\|\E_{\mathbf{X}}\bigotimes_{i=1}^n\mathbf{q}_i(X_i)-\E_{\mathbf{U}}\bigotimes_{i=1}^n\mathbf{q}_i(U_i)\right\|_1\,,
\end{equation*}
where~$\mathbf{U}$ is uniform on~$\F^n$. Put~$s=\lfloor 1/c\rfloor$ and write~$\ep(z)=\exp(2\pi\ii z/p)$. By Lemma~\ref{lem:approx}, for any fixed~$\eta>0$, we can write
\begin{equation*}
 f_i(x)=g_i(x)+E_i(x)\,,\qquad
 g_i(x)=\sum_{P\in\mathcal S_i}c_{i,P}\ep(P(x))\,,\qquad 0\le g_i\le 1\,,
\end{equation*}
where each list~$\mathcal S_i$ consists of at most~$L=L(s,\eta)$ polynomials of degree at most~$s$ with zero constant term. Moreover,~$|\E_x E_i(x)\ep(-P(x))|\le\eta$ for every~$P$ of degree at most~$s$.

We expand both tensor products using~$\mathbf{q}_i=(1-g_i,g_i)+(-E_i,E_i)$ and focus on the terms containing no error vectors. In the phase expansion of~$(1-g_i,g_i)$, the constant coefficient~$(1-c_{i,0},c_{i,0})$ has~$\ell_1$-norm one. For each nonzero~$P\in\mathcal S_i$, Lemma~\ref{lem:approx} relates the coefficient~$c_{i,P}$ of~$g_i$ to the correlation of the original coordinate function~$f_i$ with~$\ep(P)$, giving
\begin{equation*}
 \norm{(-c_{i,P},c_{i,P})}_1=2|c_{i,P}|\le 2\abs{\E_x f_i(x)\ep(-P(x))}\le \frac{2}{\pi}+o(1)\,,
\end{equation*}
independently of the bias of~$f_i$. For the last inequality, rotate the correlation so that it is real and nonnegative. Since~$0\le f_i\le1$, the real part of the rotated correlation is at most the average of the positive part of the resulting cosine, which is~$1/\pi+o(1)$ (Appendix~\ref{app:approx}).

Any~$t-1$ coordinates of~$\mathbf{X}$ are independent and uniform, so terms with fewer than~$t$ nonconstant phases cancel between the two expectations. For every remaining term, the~$\ell_1$-norm of the tensor coefficient is the product of the individual coefficient norms and is therefore at most~$(2/\pi+o(1))^t$.

\paragraph{Counting the phase tuples.}
The expansion may still contain as many as~$L^n$ terms. We show in Proposition~\ref{prop:tuples} that for any fixed~$M>0$, at most~$e^{o(n)}$ tuples~$(P_i)\in\prod_i\mathcal S_i$ satisfy
\begin{equation*}
 \left|\E_{\mathbf{X}\in C}\ep\left(\sum_{i=1}^n P_i(X_i)\right)\right|\ge e^{-Mn}\,.
\end{equation*}
For~$M>\log L$, the remaining averages contribute at most~$L^ne^{-Mn}=o(1)$ in absolute value. The same estimate holds for~$\mathbf{U}$ by taking~$C=\F^n$.

For linear phases, this condition means that the frequency vector lies in~$C^\perp$. In general, write~$P_i(x)=\sum_{j=1}^s b_{j,i}x^j$. By successive differencing, starting with the highest degree, we obtain for each~$1\le j\le s$
\begin{equation*}
 \lambda_i b_{j,i}B(\alpha_i)=A_j(\alpha_i)\,,\qquad
 \deg A_j\le n-2-j(t-2)+u\,,
\end{equation*}
where~$\lambda_i=\prod_{\ell\ne i}(\alpha_i-\alpha_\ell)$ and~$B$ is a common nonzero polynomial of degree at most~$u=O(n/\log p)$.

Although~$u=o(n)$, the number~$p^u$ of monic denominators of degree~$u$ can be exponential in~$n$. Fix~$j$ and the positions where~$B$ vanishes. Let~$\mathcal R$ denote the resulting set of rational functions~$A_j/B$. At each remaining position, the values of all functions in~$\mathcal R$ belong to a list of size at most~$L$. A sum of~$r$ such functions therefore takes at most~$(r+1)^L$ values there, since only the multiplicities of the list elements matter.

For fixed~$r$, the degree bounds imply that these values determine the sum, giving at most~$(r+1)^{Ln}$ sums. Write~$R_1+\cdots+R_r=P/Q$ in lowest terms and let~$G_\ell$ be the reduced monic denominator of~$QR_\ell$. Since~$QR_\ell=P-\sum_{h\ne\ell}QR_h$,~$G_\ell$ divides both the denominator of~$R_\ell$ and the product of the other denominators. A divisor count shows that for at least half of the ordered tuples, all~$G_\ell$ belong to a common set of size~$e^{o(n)}$. Applying Jeronimo's list recovery bound~\cite{jeronimo} to the polynomials~$QG_\ell R_\ell$, we obtain in Lemma~\ref{lem:row}
\begin{equation*}
 \frac{|\mathcal R|^r}{2}\le (r+1)^{Ln}e^{o(n)}\,,\qquad
 \frac{\log|\mathcal R|}{n}\le\frac{L\log(r+1)}{r}+o(1)\,.
\end{equation*}
Letting~$n\to\infty$ and then~$r\to\infty$ gives~$|\mathcal R|\le e^{o(n)}$. Since~$\sum_{v\le u}\binom nv L^v=e^{o(n)}$, allowing for the zeros of~$B$ and the entries there still gives~$e^{o(n)}$ possibilities for each of the~$s$ rows.

\paragraph{Bounding the error terms.}
Let~$J$ index the error vectors~$(-E_i,E_i)$ in the expansion. For~$|J|\le\tau n$ with~$\tau>0$ sufficiently small, conditioning on these positions leaves, up to affine maps, a Reed--Solomon code of dimension~$t-1-|J|$. Since~$|E_i|\le1$, the preceding argument gives~$2^{|J|}(2/\pi)^{t-|J|}e^{o(n)}$ for this~$J$.

For~$|J|>\tau n$ the difficulty is that small phase correlations do not imply small pointwise errors. Put~$k=s+1$ and fix~$1/k<\sigma<c$, so~$t-1\ge\sigma n$ for large~$n$. Our inverse theorem (Theorem~\ref{thm:inverse}) shows that if~$|h_i|\le1$ and~$\bigl|\E_{\mathbf{X}}\prod_i h_i(X_i)\bigr|\ge e^{-Mn}$ for fixed~$M>0$, then all but at most~$\tau n/2$ functions correlate with phases of degree at most~$k-1$, with correlation threshold~$\delta=\delta(k,\sigma,M,\tau)>0$.

We use induction on~$k$. Taking differences in directions~$\mathbf{v}$ vanishing on a suitable set allows us to delete those coordinates. The projection onto the remaining~$N$ coordinates has dimension~$\min\{t-1,N\}$. The projected code either has full dimension, so the average factors, or has rate above~$1/(k-1)$, so we can apply induction to~$h_i(x+v_i)\overline{h_i(x)}$.

How can we recover a phase for~$h_i$ when the phase for its difference may depend on the entire direction~$\mathbf{v}$? After fixing a small set of error positions, we select for each of many directions a tuple giving both a large product of local correlations and a large phase average on the remaining code. The latter gives the common denominator needed to apply Lemma~\ref{lem:row} again.

For a suitable integer~$q$, set~$\mathbf{v}^{(4)}=\mathbf{v}^{(3)}+q(\mathbf{v}^{(1)}-\mathbf{v}^{(2)})$. After restricting the directions, the four-point test gives bounded lists for the linear combination of the leading coefficient rows with weights~$(q,-q,1,-1)$. Multiplying the four denominators gives a common denominator of degree~$o(n)$. Thus only~$e^{o(n)}$ test vectors can occur.

When the first three directions are independent and uniform, all four lie in the restricted set with probability at least~$e^{-O(n)}$. By independence on small coordinate sets, this would be impossible if every test value had sufficiently small probability at many coordinates. In Section~\ref{sec:integration} we thus obtain, after a further restriction, a leading coefficient~$a_i v_i+c_i$ outside an arbitrarily small fraction of coordinates. At degree~$r$, subtracting its value at~$\mathbf{v}^0$ leaves~$a_i(v_i-v_i^0)$, precisely the coefficient of~$x^r$ in~$\frac{a_i}{r+1}((x+v_i-v_i^0)^{r+1}-x^{r+1})$. We can thus cancel the leading term and repeat the argument.

\paragraph{Combining the estimates.}
Taking~$M=2+\log 4$ in Theorem~\ref{thm:inverse} and then~$\eta<\delta$, we bound both product averages by~$e^{-Mn}$ whenever~$|J|>\tau n$, since~$|J|$ factors are of the form~$\pm E_i$. Summing over all~$J$ and output strings costs at most~$4^n$. Thus, with~$\kappa=2/\pi$,
\begin{equation*}
 2\Delta_{a,\mathbf{U}}\le\kappa^t e^{o(n)}\sum_{j\le\tau n}\binom nj(2/\kappa)^j+2e^{-2n}\,.
\end{equation*}
The sum is at most~$\exp(n(H(\tau)+\tau\log(2/\kappa)))$, where~$H$ denotes binary entropy. Letting~$n\to\infty$ and then~$\tau\to0$ gives~$\Delta_{a,\mathbf{U}}\le\kappa^t e^{o(n)}$ and hence, by the triangle inequality,~$\Delta_{a,b}\le 2\kappa^t e^{o(n)}$.

\subsection{Related Works}

\paragraph{a) Physical-bit and Hamming-weight leakage.}
Motivated by the probing model of Ishai, Sahai, and Wagner~\cite{isw03}, several works have studied the resilience of Shamir's secret sharing scheme against physical-bit leakage, which reveals selected bits in the binary representation of each share. Maji et al.~\cite{physical} studied this problem over prime fields. Subsequent works extended the analysis to fields of composite order~\cite{maji24ec} and linear code-based secret sharing schemes over binary extension fields~\cite{ng25ec}. Hamming-weight leakage reveals the number of ones in the binary representation of a share. It has been studied for inner-product masking over binary extension fields~\cite{bhmy26} and additive secret sharing~\cite{bhmsy26}.

\paragraph{b) Leakage attacks and codeword reconstruction.}
A complementary line of research studies the limitations of local leakage resilience. Guruswami and Wootters~\cite{gw16,gw17} connected local leakage in Shamir's scheme with the repair of Reed--Solomon codes. For polynomial-size prime fields, Nielsen and Simkin~\cite{ns} showed that resilience to 1-bit leakage can fail at reconstruction thresholds of order~$n/\log n$. Hoffmann and Simkin~\cite{hs23} showed that this limitation persists when a constant fraction of the leakage outputs are replaced by random noise. Other works related nonlinear repair over prime fields to leakage of a constant number of bits per share in certain parameter ranges~\cite{cstw23,ct22,ng24}. More recently, Boudgoust and Simkin~\cite{bs26} studied the limits of resilience to logarithmic-bit leakage in schemes with linear reconstruction, considering both secret recovery and the problem of distinguishing two prescribed secrets.

\paragraph{c) List decoding and list recovery of Reed--Solomon codes.}
List decoding seeks all codewords within a given Hamming distance of a received word, while list recovery seeks all codewords agreeing with prescribed lists of symbols in sufficiently many positions. Sudan~\cite{sudan97} introduced a list decoding algorithm for Reed--Solomon codes based on polynomial interpolation. Guruswami and Sudan~\cite{gs99} improved the decoding radius to the Johnson radius. Subsequent works made further progress beyond this radius and towards list decoding capacity~\cite{agglz25,bgm24,glstw24,rw14,st20}. More recently, Brakensiek et al.~\cite{bcpzz} developed an algorithm for list decoding Reed--Solomon codes up to capacity over prime fields. Jeronimo~\cite{jeronimo} obtained polynomial bounds on the list size independent of the field size, including bounds for list recovery. Dao et al.~\cite{dkt26} also obtained list decoding and list recovery bounds for arbitrary evaluation points. In Section~\ref{sec:count}, we use Jeronimo's polynomial list recovery bound to count coefficient rows with an unknown common denominator.

\subsection{Organization of the Paper}

Section~\ref{sec:pre} gives the definitions and states our main theorem. Section~\ref{sec:den} proves the common-denominator condition and counts phase tuples with large averages. In Section~\ref{sec:integration}, we recover polynomial phases from correlated differences. We use this result in Section~\ref{sec:inverse} to prove the product inverse theorem. Section~\ref{sec:joint} and Appendix~\ref{app:lower} prove the upper and lower bounds in Theorem~\ref{thm:main}, respectively. Appendix~\ref{app:approx} proves the phase approximation lemma. Appendix~\ref{app:local} treats local frequencies and the four-point test. Appendix~\ref{app:fiber} proves Lemma~\ref{lem:fiber} on projections and conditional distributions.

\section{Preliminaries}\label{sec:pre}

Throughout the paper, we write~$[n]=\{1,\ldots,n\}$ and use natural logarithms. For a vector~$\mathbf{X}=(X_i)_{i\in I}$ and a subset~$J\subseteq I$, we write~$\mathbf{X}|_J=(X_i)_{i\in J}$ for the restriction of~$\mathbf{X}$ to~$J$. Expectations over finite sets are taken with respect to the uniform distribution unless otherwise specified, and we abbreviate~$\E_{x\in\F}$ as~$\E_x$.
Unless stated otherwise, all field operations are in the prime field~$\F$.
For~$u\in\F$, we write~$\ep(u)=\exp(2\pi\ii u/p)$.

For~$u\in[0,1]$, let~$H(u)=-u\log u-(1-u)\log(1-u)$ denote the binary entropy function, with the convention~$0\log 0=0$.
We will use the standard entropy bound (see, e.g.,~\cite{roth})
\begin{equation}\label{eq:entropy}
 \sum_{j=0}^{\lfloor un\rfloor}\binom{n}{j}\le e^{nH(u)}
 \qquad (0\le u\le 1/2)\,.
\end{equation}

\subsection{The leakage experiment and the main theorem}

\begin{definition}[Shamir's secret sharing scheme]\label{def:shamir}
Fix integers~$1\le t\le n<p$ and an ordered tuple~$\boldsymbol{\alpha}=(\alpha_1,\ldots,\alpha_n)\in(\F^*)^n$ of distinct nonzero evaluation points. For a secret~$a\in\F$, Shamir's $(n,t)$-secret sharing scheme samples independent uniform coefficients~$A_1,\ldots,A_{t-1}\in\F$ and sets
\begin{equation}\label{eq:shares}
 S_a(T)=a+\sum_{j=1}^{t-1} A_j T^j,\qquad X^{(a)}_i=S_a(\alpha_i)\quad(i\in[n])\,.
\end{equation}
The \emph{reconstruction rate} is~$t/n$.
\end{definition}

By Lagrange interpolation, any~$t$ shares uniquely determine~$S_a(T)$ and hence the secret~$a=S_a(0)$.
For~$1\le j<t$, the joint distribution of any~$j$ shares is uniform on~$\F^j$ for every~$a\in\F$.
Thus fewer than~$t$ shares reveal no information about the secret.

\begin{definition}[1-bit local leakage]\label{def:leakage}
	For each~$a\in\F$, write~$\mathbf{X}^{(a)}=(X_1^{(a)},\ldots,X_n^{(a)})$ for the random share vector for secret~$a$ as in Definition~\ref{def:shamir}. It is uniformly distributed on the set
	\begin{equation*}
		\left\{(P(\alpha_1),\ldots,P(\alpha_n))\ \middle|\, P\in\F[T],\ \deg P<t,\ P(0)=a\right\}\subseteq\F^n\,.
	\end{equation*}
	A \emph{1-bit local leakage function} is a tuple~$\mathbf{f}=(f_1,\ldots,f_n)$ of Boolean maps $f_i\colon\F\to\{0,1\}$. For~$\mathbf{x}=(x_1,\ldots,x_n)\in\F^n$, define the \emph{leakage transcript} by
	\begin{equation*}
		\mathbf{f}(\mathbf{x}):=(f_1(x_1),\ldots,f_n(x_n))\in\{0,1\}^n\,.
	\end{equation*}
	For a secret~$a\in\F$ and a 1-bit local leakage function~$\mathbf{f}$, the \emph{leakage distribution} is the distribution of the random variable~$\mathbf{f}(\mathbf{X}^{(a)})$, which takes values in~$\{0,1\}^n$.
\end{definition}

For the analysis, let~$\mathbf{U}$ be uniformly distributed on~$\F^n$. Given a 1-bit local leakage function~$\mathbf{f}$, we call~$\mathbf{f}(\mathbf{U})$ the \emph{comparison transcript} and its distribution the \emph{comparison distribution}.

\begin{definition}[Statistical distance]\label{def:sd}
	The statistical distance between two random variables~$Y$ and~$Z$ taking values in the same finite set~$\Omega$ is defined by
	\begin{equation*}
		\SD(Y,Z):=\frac12\sum_{y\in\Omega}
		\abs{\Pr(Y=y)-\Pr(Z=y)}\,.
	\end{equation*}
\end{definition}

\begin{definition}[Local leakage resilience]\label{def:resilience}
	Fix~$n,t,p,\boldsymbol{\alpha}$ as in Definition~\ref{def:shamir}. For~$a,b\in\F$, define the worst-case statistical distances
	\begin{align}
		\Delta_{a,\mathbf{U}}&:=\max_{\mathbf{f}}
		\SD\bigl(\mathbf{f}(\mathbf{X}^{(a)}),\mathbf{f}(\mathbf{U})\bigr)\,,\label{eq:ind}\\
		\Delta_{a,b}&:=\max_{\mathbf{f}}
		\SD\bigl(\mathbf{f}(\mathbf{X}^{(a)}),\mathbf{f}(\mathbf{X}^{(b)})\bigr)\,,\label{eq:pair}
	\end{align}
	where both maxima are taken over all 1-bit local leakage functions~$\mathbf{f}$. For~$\eps\ge0$, we say that Shamir's $(n,t)$-secret sharing scheme is \emph{$\eps$-resilient} against 1-bit local leakage if~$\Delta_{a,b}\le\eps$ for all~$a,b\in\F$.
\end{definition}

For each~$\mathbf{f}$, we apply the triangle inequality with~$\mathbf{f}(\mathbf{U})$ as the intermediate distribution.
Taking the maximum over~$\mathbf{f}$ gives
\begin{equation}\label{eq:triangle}
 \Delta_{a,b}\le\Delta_{a,\mathbf{U}}+\Delta_{b,\mathbf{U}}\,.
\end{equation}

The two terms on the right-hand side of~\eqref{eq:triangle} are equal.
To see this, let~$T(y)=uy+v$ with~$u\in\F^*$ and~$v\in\F$, and apply~$T$ coordinatewise to vectors.
Then~$T(\mathbf{X}^{(a)})$ has the same distribution as~$\mathbf{X}^{(T(a))}$, since the coefficients~$uA_1,\ldots,uA_{t-1}$ remain independent and uniform on~$\F$.
Moreover, $T(\mathbf{U})$ is uniform on~$\F^n$, and the map
\[
 \mathbf{f}\longmapsto\mathbf{f}\circ T:=(f_1\circ T,\ldots,f_n\circ T)
\]
is a bijection on the set of 1-bit local leakage functions, with inverse given by composition with~$T^{-1}$.
Thus, for every~$\mathbf{f}$,
\[
 \SD\bigl(\mathbf{f}(\mathbf{X}^{(T(a))}),\mathbf{f}(\mathbf{U})\bigr)
 =\SD\bigl((\mathbf{f}\circ T)(\mathbf{X}^{(a)}),(\mathbf{f}\circ T)(\mathbf{U})\bigr)\,.
\]
Maximizing over~$\mathbf{f}$ gives~$\Delta_{T(a),\mathbf{U}}=\Delta_{a,\mathbf{U}}$, so~$\Delta_{a,\mathbf{U}}$ is independent of~$a$.
The same argument gives~$\Delta_{T(a),T(b)}=\Delta_{a,b}$.
Since an affine permutation can send any ordered pair of distinct secrets to any other such pair, $\Delta_{a,b}$ is the same for all~$a\ne b$.

It follows from~\eqref{eq:triangle} that~$\Delta_{a,b}\le 2\Delta_{a,\mathbf{U}}$.
Our main theorem shows that this comparison is sharp in the exponent.
When the reconstruction rate is bounded away from zero and~$a\ne b$, both distances decay as~$(2/\pi)^t e^{o(n)}$.

\begin{theorem}[Sharp 1-bit leakage bounds]\label{thm:main}
Fix~$0<c\le1$ and let~$\kappa=2/\pi$. For all sufficiently large~$n$, all integers~$t$ with~$cn\le t\le n$, all primes~$p>n$, all choices of distinct nonzero evaluation points~$\alpha_1,\ldots,\alpha_n\in\F^*$, and all distinct secrets~$a,b\in\F$, we have
\begin{align}
	\tfrac12\kappa^{t-1} &\le \Delta_{a,\mathbf{U}}\le \kappa^t e^{o(n)}\,,\label{eq:sharpU}\\
	\cos\!\left(\frac{\pi}{2p}\right)\kappa^{t-1} &\le \Delta_{a,b}\le 2\kappa^t e^{o(n)}\,.\label{eq:sharpAB}
\end{align}
The~$o(n)$ terms are uniform over~$t,p,\boldsymbol{\alpha},a$, and~$b$ for each fixed~$c$. In particular,
\begin{equation}\label{eq:logs}
	\log\Delta_{a,\mathbf{U}}=t\log\kappa+o(n),\qquad
	\log\Delta_{a,b}=t\log\kappa+o(n)\,.
\end{equation}
\end{theorem}

Since~$t\ge cn$ and~$\kappa<1$, it follows from~\eqref{eq:logs} that both statistical distances are bounded by~$e^{-\Omega(n)}$. Thus Shamir's scheme is resilient to 1-bit local leakage at every positive constant reconstruction rate.


\subsection{Reed--Solomon codes and conditional distributions}\label{sec:codes}

For an integer~$m$, let~$\PP_m=\{P\in\F[T]\mid\deg P\le m\}$, with~$\deg 0=-\infty$ (so~$\PP_m=\{0\}$ for~$m<0$). We first recall the definition of Reed--Solomon codes.

\begin{definition}[Reed--Solomon codes]\label{def:rs}
Let~$\alpha_1,\ldots,\alpha_n\in\F$ be $n$ distinct evaluation points. For an integer~$2\le t\le n+1$, the Reed--Solomon code of length $n$ and dimension $t-1$ defined by $\boldsymbol{\alpha}=(\alpha_1,\ldots,\alpha_n)$ is
\begin{equation*}
 C=C(\boldsymbol{\alpha},t-1)=\{\ev(P)=(P(\alpha_i))_{i\in[n]}\mid P\in\PP_{t-2}\}\,.
\end{equation*}
\end{definition}

Here~$t=n+1$ gives the full space~$C(\boldsymbol{\alpha},n)=\F^n$. A uniform polynomial~$P\in\PP_{t-2}$ yields a uniform codeword~$\mathbf{X}=\ev(P)\in C$. Throughout the paper, we use~$\mathbf{X}$ for a uniform codeword of~$C$ and reserve~$\mathbf{X}^{(a)}$ for Shamir shares.

We prove the following lemma in Appendix~\ref{app:fiber}.

\begin{lemma}[Projections and conditional distributions]\label{lem:fiber}
Let~$\mathbf{X}$ be uniform on~$C=C(\boldsymbol{\alpha},t-1)$. Let~$J\subseteq[n]$ have size~$j\le t-1$ and set~$M_J(T)=\prod_{i\in J}(T-\alpha_i)$. Then~$\mathbf{X}|_J$ is uniformly distributed over~$\F^J$. Conditioned on~$\mathbf{X}|_J=\mathbf{z}$ for any~$\mathbf{z}\in\F^J$, the remaining coordinates have the form
\begin{equation}\label{eq:fiber}
 X_i=P_{\mathbf{z}}(\alpha_i)+M_J(\alpha_i)R(\alpha_i),\qquad i\in[n]\setminus J\,,
\end{equation}
where~$P_{\mathbf{z}}\in\PP_{j-1}$ is fixed by~$\mathbf{z}$ (with~$P_{\mathbf{z}}=0$ if~$J=\varnothing$) and~$R$ is uniformly distributed on~$\PP_{t-j-2}$.
\end{lemma}

For~$2\le t\le n$, writing~$S_a(T)=a+TP(T)$ in~\eqref{eq:shares} gives
\begin{equation}\label{eq:aff}
 X^{(a)}_i=a+\alpha_i X_i\quad(i\in[n]),\qquad
 \mathbf{X}\overset{\text{Unif}}{\sim} C(\boldsymbol{\alpha},t-1)\,,
\end{equation}
where ~$\mathbf{X}=\ev(P)$. Since the affine maps $x\mapsto a+\alpha_i x$ can be absorbed into the leakage functions, it suffices to analyze 1-bit local leakage from a uniformly random Reed--Solomon codeword.

\subsection{Polynomial phases and differencing}

Throughout the paper, we use the normalized inner product~$\langle f,g\rangle=\E_x f(x)\overline{g(x)}$.

\begin{definition}[Polynomial phases and correlations]\label{def:phase}
The polynomial phase associated with~$P\in\F[x]$ is the function~$x\mapsto\ep(P(x))$. For~$f\colon\F\to\CC$ and an integer~$s\ge0$, define
\begin{equation*}
 \widehat f(P)=\E_x f(x)\ep(-P(x)),\qquad \beta_s(f)=\max_{\deg P\le s}|\widehat f(P)|\,.
\end{equation*}
We call a polynomial~$P$ \emph{normalized} if~$P(0)=0$.
\end{definition}

The coefficient~$\widehat f(P)$ is the inner product of~$f$ with the phase~$x\mapsto\ep(P(x))$. When~$P(x)=ux$, it is the ordinary Fourier coefficient at frequency~$u$. Higher-degree phases are generally not additive characters, and their phase functions are generally not pairwise orthogonal. Hence~$\widehat f(P)$ measures how strongly~$f$ aligns with each nonlinear phase, and is generally not a coordinate in an orthonormal basis.

If~$P_0=P-P(0)$, then $\widehat f(P)=\ep(-P(0))\widehat f(P_0)$, and $|\widehat f(P)|=|\widehat f(P_0)|$. Thus~$\beta_s(f)$ can equivalently be defined by maximizing only over normalized polynomials.
Moreover, affine changes of the input also preserve~$\beta_s$. For~$m\in\F^*$ and~$z\in\F$, let~$g(y)=f(z+my)$. The substitution~$x=z+my$ preserves the uniform measure and gives
\begin{equation*}
 \widehat g(P)
 =\E_x f(x)\ep\bigl(-P(m^{-1}(x-z))\bigr)
 =\widehat f(Q),
\end{equation*}
where~$Q(x)=P(m^{-1}(x-z))$. The map~$P\mapsto Q$ is a bijection of~$\PP_s$ with inverse~$Q\mapsto Q(z+my)$. Taking the maximum over~$\PP_s$ on both sides gives
\begin{equation}\label{eq:beta}
 \beta_s(g)=\beta_s(f)\,.
\end{equation}

We next bound the average absolute value of a shift correlation in terms of~$\beta_1(f)$.
For~$f,g\colon\F\to\CC$ with~$|f|,|g|\le 1$, define
\begin{equation*}
 K_{f,g}(v)=\E_x f(x+v)\overline{g(x)}\,.
\end{equation*}
By Fourier inversion and the orthogonality of additive characters,
\begin{align*}
 K_{f,g}(v)
 &=\sum_{u,u'\in\F}\widehat f(ux)\overline{\widehat g(u'x)}\ep(uv)
       \E_x\ep((u-u')x)\\
 &=\sum_{u\in\F}\widehat f(ux)\overline{\widehat g(ux)}\ep(uv)\,.
\end{align*}
Applying the Cauchy--Schwarz inequality in~$v$ and then Parseval's identity to~$K_{f,g}$ and~$g$, we obtain
\begin{align}
 \E_v|K_{f,g}(v)|
 &\le\bigl(\E_v|K_{f,g}(v)|^2\bigr)^{1/2}\notag
 =\biggl(\sum_{u\in\F}|\widehat f(ux)|^2|\widehat g(ux)|^2\biggr)^{1/2}\notag\\
 &\le\beta_1(f)\biggl(\sum_{u\in\F}|\widehat g(ux)|^2\biggr)^{1/2}
 \le\beta_1(f)\,.\label{eq:cross}
\end{align}
Here we used~$|\widehat f(ux)|\le\beta_1(f)$ for every~$u\in\F$ and~$\E_x|g(x)|^2\le 1$.

To estimate the average of a polynomial phase, we first relate differences of the phase to differences of its exponent.
We then use repeated differencing to reduce the exponent to an affine polynomial.

\begin{definition}[Difference operators]\label{def:diff}
For~$F\colon V\to\F$ and~$G\colon V\to\CC$ on a vector space~$V$ over~$\F$, the additive and multiplicative differences in direction~$\mathbf{h}\in V$ are defined as
\begin{equation*}
 \Delta_{\mathbf{h}} F(\mathbf{X})=F(\mathbf{X}+\mathbf{h})-F(\mathbf{X}),\qquad
 \partial_{\mathbf{h}} G(\mathbf{X})=G(\mathbf{X}+\mathbf{h})\overline{G(\mathbf{X})}\,.
\end{equation*}
\end{definition}

By Definition~\ref{def:diff}, we immediately have $\partial_{\mathbf{h}}\ep(F)=\ep(\Delta_{\mathbf{h}}F)$.
The next lemma allows the direction at each step to be chosen from a different subspace.

\begin{lemma}[Restricted differences]\label{lem:diff}
Let~$j\ge 1$ be an integer, let~$V$ be a finite vector space over~$\F$, and let~$W,W_1,\ldots,W_j\le V$ be fixed subspaces. For~$\mathbf{X}$ uniform on~$V$ and independent uniform directions $\mathbf{h}_1\in W_1,\ldots,\mathbf{h}_j\in W_j$, we have
\begin{align}
 \abs{\E_{\mathbf{X}} G(\mathbf{X})}^2
 &\le \E_{\mathbf{X}}\abs{\E_{\mathbf{h}\in W}G(\mathbf{X}+\mathbf{h})}^2
 =\E_{\mathbf{X}}\E_{\mathbf{h}\in W}\partial_{\mathbf{h}} G(\mathbf{X})\,,\label{eq:diff}\\
 \abs{\E_{\mathbf{X}}\ep(F(\mathbf{X}))}^{2^j}
 &\le\E_{\mathbf{h}_1\in W_1,\ldots,\mathbf{h}_j\in W_j}\E_{\mathbf{X}}
 \ep\bigl(\Delta_{\mathbf{h}_j}\cdots\Delta_{\mathbf{h}_1}F(\mathbf{X})\bigr)\,.\label{eq:iterate}
\end{align}
\end{lemma}


\begin{proof}
Since, for each fixed $\mathbf{h}\in W$, $\mathbf{X}+\mathbf{h}$ ranges over $V$ as $\mathbf{X}$ ranges over all vectors in $V$, we have
\begin{equation*}
	\E_{\mathbf{X}} G(\mathbf{X})=\E_{\mathbf{X}}\E_{\mathbf{h}\in W}G(\mathbf{X}+\mathbf{h})\,.
\end{equation*}
Then, by applying Cauchy--Schwarz to the functions~$1$ and~$\E_{\mathbf{h}}G(\mathbf{X}+\mathbf{h})$ (as a function of $\mathbf{X}$), we prove the inequality~\eqref{eq:diff}. To obtain the equality, expand the squared modulus using two independent directions~$\mathbf{h},\mathbf{h}'\in W$, which gives
\begin{equation*}
 \E_{\mathbf{X}}\abs{\E_{\mathbf{h}}G(\mathbf{X}+\mathbf{h})}^2
 =\E_{\mathbf{X},\mathbf{h},\mathbf{h}'}G(\mathbf{X}+\mathbf{h})\overline{G(\mathbf{X}+\mathbf{h}')}\,.
\end{equation*}
For fixed~$\mathbf{h}'$, the map~$(\mathbf{X},\mathbf{h})\mapsto(\mathbf{Y},\mathbf{v})=(\mathbf{X}+\mathbf{h}',\mathbf{h}-\mathbf{h}')$ is a bijection on~$V\times W$. It satisfies~$\mathbf{X}+\mathbf{h}=\mathbf{Y}+\mathbf{v}$ and~$\mathbf{X}+\mathbf{h}'=\mathbf{Y}$. Hence,
\begin{equation*}
 \E_{\mathbf{X},\mathbf{h},\mathbf{h}'}G(\mathbf{X}+\mathbf{h})\overline{G(\mathbf{X}+\mathbf{h}')}
 =\E_{\mathbf{Y},\mathbf{v}}G(\mathbf{Y}+\mathbf{v})\overline{G(\mathbf{Y})}
 =\E_{\mathbf{Y},\mathbf{v}}\partial_{\mathbf{v}}G(\mathbf{Y})\,.
\end{equation*}
Then, relabeling~$\mathbf{Y},\mathbf{v}$ as~$\mathbf{X},\mathbf{h}$ proves~\eqref{eq:diff}. In particular, the difference average is real and nonnegative.

Next, we prove~\eqref{eq:iterate} by induction on~$j$. For~$j=1$, apply~\eqref{eq:diff} to~$G=\ep\circ F$ and~$W=W_1$, and the result follows by~$\partial_{\mathbf{h}}\ep(F)=\ep(\Delta_{\mathbf{h}}F)$.

For the induction step, define
\begin{equation*}
 A_\ell=\E_{\mathbf{h}_1\in W_1,\ldots,\mathbf{h}_\ell\in W_\ell}\E_{\mathbf{X}}
 \ep\bigl(\Delta_{\mathbf{h}_\ell}\cdots\Delta_{\mathbf{h}_1}F(\mathbf{X})\bigr),
\end{equation*}
for~$\ell\ge1$. The case $\ell=1$ gives~$\abs{\E_{\mathbf{X}}\ep(F(\mathbf{X}))}^2\le A_1$, and~\eqref{eq:diff} shows that~$A_1\ge0$. Suppose that $\abs{\E_{\mathbf{X}}\ep(F(\mathbf{X}))}^{2^\ell}\le A_\ell$ and $A_\ell\ge0$. Write~$\mathbf{H}=(\mathbf{h}_1,\ldots,\mathbf{h}_\ell)$ and
\begin{equation*}
 G_{\mathbf{H}}(\mathbf{X})=\ep\bigl(\Delta_{\mathbf{h}_\ell}\cdots\Delta_{\mathbf{h}_1}F(\mathbf{X})\bigr),
 \qquad Z_{\mathbf{H}}=\E_{\mathbf{X}}G_{\mathbf{H}}(\mathbf{X})\,,
\end{equation*}
so that~$A_\ell=\E_{\mathbf{H}}Z_{\mathbf{H}}$. Since~$A_\ell\ge0$, by the Cauchy--Schwarz inequality in~$\mathbf{H}$, we have
\begin{equation*}
 A_\ell^2=\abs{\E_{\mathbf{H}}Z_{\mathbf{H}}}^2\le\E_{\mathbf{H}}|Z_{\mathbf{H}}|^2\,.
\end{equation*}
Moreover, for each fixed~$\mathbf{H}$, equation~\eqref{eq:diff} with direction space~$W_{\ell+1}$ gives
\begin{equation*}
\begin{aligned}
 |Z_{\mathbf{H}}|^2
 &\le\E_{\mathbf{h}_{\ell+1}\in W_{\ell+1}}\E_{\mathbf{X}}\partial_{\mathbf{h}_{\ell+1}}G_{\mathbf{H}}(\mathbf{X})\\
 &=\E_{\mathbf{h}_{\ell+1}\in W_{\ell+1}}\E_{\mathbf{X}}
 \ep\bigl(\Delta_{\mathbf{h}_{\ell+1}}\Delta_{\mathbf{h}_\ell}\cdots\Delta_{\mathbf{h}_1}F(\mathbf{X})\bigr)\,.
\end{aligned}
\end{equation*}
Hence, averaging over~$\mathbf{H}$ yields~$A_\ell^2\le A_{\ell+1}$, and the induction hypothesis therefore gives
\begin{equation*}
 \abs{\E_{\mathbf{X}}\ep(F(\mathbf{X}))}^{2^{\ell+1}}\le A_\ell^2\le A_{\ell+1}\,.
\end{equation*}
Finally, applying the equality in~\eqref{eq:diff} to each fixed~$\mathbf{H}$ yields
\begin{equation*}
 A_{\ell+1}
 =\E_{\mathbf{H},\mathbf{X}}\abs{\E_{\mathbf{h}_{\ell+1}\in W_{\ell+1}}G_{\mathbf{H}}(\mathbf{X}+\mathbf{h}_{\ell+1})}^2
 \ge0\,.
\end{equation*}
This completes the induction and shows that every iterated difference average is nonnegative.\qed
\end{proof}

We now apply Lemma~\ref{lem:diff} to bound the average of a polynomial phase over~$\F$.
Let~$P\in\F[x]$ have degree~$1\le j<p$ and leading coefficient~$b\ne0$.
For any~$h\in\F$, the binomial theorem gives
\begin{equation*}
 \Delta_hP(x)=jhb\,x^{j-1}+\text{terms of lower degree}\,.
\end{equation*}
Iterating this calculation gives, for any~$h_1,\ldots,h_j\in\F$,
\begin{equation}\label{eq:lead}
 \Delta_{h_j}\cdots\Delta_{h_1}P(x)=j!\,b\prod_{\ell=1}^j h_\ell,
\end{equation}
and $\Delta_{h_{j-1}}\cdots\Delta_{h_1}P(x)$ is affine in~$x$, with linear coefficient~$j!\,b\prod_{\ell=1}^{j-1}h_\ell$.

For~$j\ge2$, take unrestricted directions in~$\F$ and apply~\eqref{eq:iterate} with~$j-1$ differences. If every direction is nonzero, the remaining affine phase is nonconstant because~$j!\,b\ne0$ in~$\F$. Its~$x$-average therefore vanishes by orthogonality. If one direction is zero, the averaged phase has modulus~$1$. Consequently,
\begin{equation}\label{eq:weyl}
 \abs{\E_x\ep(P(x))}^{2^{j-1}}
 \le\Pr(h_\ell=0\text{ for some }\ell\in[j-1])
 \le\frac{j-1}{p}\,.
\end{equation}
For~$j=1$, the same bound follows directly from orthogonality. For~$s\ge1$, put
\begin{equation*}
 \mu_s(p)=\max_{1\le j\le s}((j-1)/p)^{1/2^{j-1}}
 \qquad(p>s)\,.
\end{equation*}
For fixed~$s$, we have~$\mu_s(p)\to0$ as~$p\to\infty$. For distinct normalized polynomials~$P_1,P_2\in\PP_s$, applying~\eqref{eq:weyl} to~$P_1-P_2$ gives
\begin{equation*}
 |\langle\ep(P_1),\ep(P_2)\rangle|\le\mu_s(p).
\end{equation*}
Thus the phases associated with distinct normalized polynomials of bounded degree become uniformly almost orthogonal as~$p\to\infty$.

\subsection{Tensor representation of the joint distribution}\label{sec:tensor}

\begin{definition}[Output vectors and discrepancy]\label{def:output}
For~$\mathbf{v}_1,\ldots,\mathbf{v}_n\in\CC^2$ (indexed by~$\{0,1\}$), the tensor~$\bigotimes_{i=1}^n \mathbf{v}_i\in\CC^{\{0,1\}^n}$ has entry~$\prod_{i=1}^n \mathbf{v}_i(y_i)$ at~$\mathbf{y}\in\{0,1\}^n$. Under the $\ell_1$-norm~$\|\mathbf{v}\|_1=\sum_{\mathbf{y}}|\mathbf{v}(\mathbf{y})|$, factoring the sum gives
\begin{equation}\label{eq:l1}
 \norm{\bigotimes_{i=1}^n \mathbf{v}_i}_1
 =\sum_{\mathbf{y}\in\{0,1\}^n}\prod_{i=1}^n |\mathbf{v}_i(y_i)|
 =\prod_{i=1}^n\|\mathbf{v}_i\|_1\,.
\end{equation}
For maps~$\mathbf{q}_i\colon\F\to\CC^2$, define the multilinear discrepancy vector
\begin{equation}\label{eq:vector}
 \Cdiff_C(\mathbf{q})=\E_{\mathbf{X}\in C}\bigotimes_{i=1}^n \mathbf{q}_i(X_i)
          -\E_{\mathbf{U}}\bigotimes_{i=1}^n \mathbf{q}_i(U_i)\,.
\end{equation}
\end{definition}

For a 1-bit local leakage function~$\mathbf{f}$, set~$\mathbf{q}_i(x)=(1-f_i(x),f_i(x))$.
Since~$f_i(x)$ takes values in~$\{0,1\}$, the vector~$\mathbf{q}_i(x)$ has a single nonzero entry, equal to~$1$ at index~$f_i(x)$.
Thus, for any input~$\mathbf{x}\in\F^n$ and transcript~$\mathbf{y}\in\{0,1\}^n$,
\[
 \left(\bigotimes_{i=1}^n\mathbf{q}_i(x_i)\right)(\mathbf{y})
 =\prod_{i=1}^n\ind_{\{f_i(x_i)=y_i\}}
 =\ind_{\{\mathbf{f}(\mathbf{x})=\mathbf{y}\}}\,.
\]
For any random input~$\mathbf{Z}$, the expectation of this indicator is the probability that~$\mathbf{f}(\mathbf{Z})=\mathbf{y}$.
Applying this identity to~$\mathbf{X}$ and~$\mathbf{U}$ in~\eqref{eq:vector} gives
\[
 \Cdiff_C(\mathbf{q})(\mathbf{y})
 =\Pr\bigl(\mathbf{f}(\mathbf{X})=\mathbf{y}\bigr)
 -\Pr\bigl(\mathbf{f}(\mathbf{U})=\mathbf{y}\bigr)\,.
\]
Summing the absolute values over all transcripts and using Definition~\ref{def:sd}, we obtain
\begin{align*}
 \|\Cdiff_C(\mathbf{q})\|_1
 &=\sum_{\mathbf{y}\in\{0,1\}^n}
 \bigl|\Pr(\mathbf{f}(\mathbf{X})=\mathbf{y})-\Pr(\mathbf{f}(\mathbf{U})=\mathbf{y})\bigr|\\
 &=2\SD\bigl(\mathbf{f}(\mathbf{X}),\mathbf{f}(\mathbf{U})\bigr)\,.
\end{align*}

\subsection{Three estimates for products}\label{sec:estimates}

The proofs in Sections~\ref{sec:den}--\ref{sec:joint} use three estimates, each addressing one of the following questions.
\begin{enumerate}
	\item \emph{Approximation:} How can one approximate a bounded function by a short phase sum?
	\item \emph{Counting:} How many phase tuples can have a large average on a code?
	\item \emph{Inverse structure:} When does a large product average force structure in the individual functions?
\end{enumerate}

The first estimate approximates a function on~$\F$ by a short sum of polynomial phases. 

\begin{lemma}[Approximation by polynomial phases]\label{lem:approx}
Fix an integer~$s\ge 1$ and~$\eta>0$. There exist~$L=L(s,\eta)$ and~$p_0(s,\eta)$ such that for every prime~$p\ge p_0$ and every~$f\colon\F\to\CC$ with~$|f|\le 1$, there is a set~$\mathcal S$ of at most~$L$ normalized polynomials in $\PP_s$, containing~$0$, and an approximant~$g=\sum_{P\in\mathcal S}c_P\ep(P)$ satisfying
\begin{equation}\label{eq:approx}
 |g|\le 1,\qquad \beta_s(f-g)\le\eta,\qquad |c_P|\le|\widehat f(P)|\quad(P\in\mathcal S)\,.
\end{equation}
If~$0\le f\le 1$, then~$g$ can be chosen so that~$0\le g\le 1$, $c_0\in[0,1]$, and
\begin{equation}\label{eq:harmonic}
 2|c_P|\le 2|\widehat f(P)|\le\kappa+\omega_s(p)
 \qquad(0\ne P\in\mathcal S)\,,
\end{equation}
where~$\omega_s(p)\ge 0$ tends to~$0$ as~$p\to\infty$, independently of~$\eta$.
\end{lemma}


The second estimate counts phase tuples whose combined phase has a large average on a code. Let~$C=C(\boldsymbol{\alpha},t-1)\subseteq\F^n$ be the Reed--Solomon code, and let~$\mathbf{X}$ be uniform on~$C$. Each tuple~$(P_i)_{i=1}^n$ chooses, for every~$i$, a normalized polynomial~$P_i\in \PP_s$ from a list of at most~$L$ candidates. The following proposition shows that only a subexponential number of such tuples can have an unusually large combined phase average on~$C$, even though there may be~$L^n$ tuples in total.

\begin{proposition}[Counting phase tuples]\label{prop:tuples}
Fix~$0<\sigma\le 1$, $M>0$, and positive integers~$s,L$. Suppose~$t-1\ge\sigma n$ and each list~$\mathcal S_i$ consists of at most~$L$ normalized polynomials of degree at most~$s$. Then at most~$e^{o(n)}$ tuples~$(P_i)_{i=1}^n\in\prod_{i=1}^n\mathcal S_i$ satisfy
\begin{equation}\label{eq:largephase}
 \abs{\E_{\mathbf{X}\in C}\ep\biggl(\sum_{i=1}^n P_i(X_i)\biggr)}\ge e^{-Mn}\,.
\end{equation}
\end{proposition}


The third estimate controls product averages containing many approximation errors. It converts a global lower bound into local phase correlations at all but a prescribed small fraction of coordinates.

\begin{theorem}[Inverse theorem for products]\label{thm:inverse}
Fix an integer~$k\ge 2$, a rate~$1/k<\sigma\le 1$, and constants~$M,\zeta>0$.
There exist~$\delta>0$ and~$n_0$, depending only on~$k,\sigma,M,\zeta$, with the following property.
Suppose that~$n\ge n_0$ and~$t-1\ge\sigma n$.
If~$f_1,\ldots,f_n\colon\F\to\CC$ satisfy~$|f_i|\le 1$ for all~$i\in[n]$ and
\begin{equation}\label{eq:inverse}
 \abs{\E_{\mathbf{X}\in C}\prod_{i=1}^n f_i(X_i)}\ge e^{-Mn}\,,
\end{equation}
then~$\beta_{k-1}(f_i)\ge\delta$ for all but at most~$\zeta n$ indices~$i\in[n]$.
\end{theorem}

Equivalently, if more than~$\zeta n$ coordinates satisfy~$\beta_{k-1}(f_i)<\delta$, then the product average has modulus less than~$e^{-Mn}$.


\section{A Common Denominator for Phase Coefficients}\label{sec:den}

In this section, we prove Proposition~\ref{prop:tuples}. We first show that the lower bound in~\eqref{eq:largephase} imposes a common-denominator condition on all nonconstant coefficient rows. We then use list recovery for rational functions to show that each such row has at most $e^{o(n)}$ possible values.

\subsection{The common-denominator condition and its moment form}
For each $i\in[n]$, write $P_i(x)=\sum_{j=0}^{s} b_{j,i}x^j$. For $1\le j\le s$, we call $\mathbf{b}_j=(b_{j,1},\ldots,b_{j,n})$ the $j$-th coefficient row. Define
\[L_{\boldsymbol{\alpha}}(T)=\prod_{i=1}^{n}(T-\alpha_i),
\qquad
\lambda_i=L_{\boldsymbol{\alpha}}'(\alpha_i)=\prod_{\ell\ne i}(\alpha_i-\alpha_\ell)\in\F^*.\]
Fix $I\subseteq[n]$ and a nonnegative integer $u$. We say that the coefficient rows satisfy the \emph{common-denominator condition} on $I$ with parameter $u$ if there exists a nonzero polynomial $B\in\PP_u$ such that, for each $1\le j\le s$, there exists a polynomial $A_j\in\PP_{n-2-j(t-2)+u}$ satisfying
\begin{equation}\label{eq:den}
	\lambda_i b_{j,i} B(\alpha_i)=A_j(\alpha_i)
	\qquad (i\in I).
\end{equation}

When $I=[n]$, the following lemma gives an equivalent characterization of the common-denominator condition for a single coefficient row.

\begin{lemma}\label{lem:mom}
Fix $1\le j\le s$ and an integer $0\le u\le j(t-2)$. Let $B\in\PP_u$ be a nonzero polynomial. Then there exists a polynomial $A_j\in\PP_{n-2-j(t-2)+u}$ satisfying~\eqref{eq:den} for all $i\in[n]$ if and only if
\begin{equation}\label{eq:mom}
	\sum_{i=1}^{n} b_{j,i} B(\alpha_i) Q(\alpha_i)=0\qquad \text{for every } Q\in\PP_{j(t-2)-u}.
\end{equation}
\end{lemma}
\begin{proof}
Since the evaluation points $\alpha_1,\ldots,\alpha_n$ are pairwise distinct, Lagrange interpolation yields a unique polynomial $A_j\in\PP_{n-1}$ satisfying $A_j(\alpha_i)=\lambda_i b_{j,i}B(\alpha_i), i\in[n]$. For any polynomial $Q$ with $\deg(A_jQ)\le n-1$, the Lagrange interpolation formula gives
\[A_j(T)Q(T)=\sum_{i=1}^{n}\frac{A_j(\alpha_i)Q(\alpha_i)}{\lambda_i}\prod_{\ell\ne i}(T-\alpha_\ell).\]
Comparing the coefficients of $T^{n-1}$ on both sides, we obtain
\[[T^{n-1}](A_jQ)=\sum_{i=1}^{n}\frac{A_j(\alpha_i)Q(\alpha_i)}{\lambda_i}=\sum_{i=1}^{n}b_{j,i}B(\alpha_i)Q(\alpha_i).\]
\noindent\textbf{Sufficiency.}
Suppose that~\eqref{eq:mom} holds. If $A_j=0$, the claim is immediate. Otherwise, suppose for contradiction that $\deg A_j\geq n-1-j(t-2)+u$. Since $\deg A_j\le n-1$, we have
\[0\le n-1-\deg A_j\le j(t-2)-u.\]
Take $Q(T)=T^{n-1-\deg A_j}\in\PP_{j(t-2)-u}$. Since $\deg(A_jQ)=n-1$, the coefficient of $T^{n-1}$ in $A_jQ$ is nonzero, which contradicts \eqref{eq:mom}. Thus $A_j\in\PP_{n-2-j(t-2)+u}$.

\noindent\textbf{Necessity.}
Conversely, suppose that $A_j\in\PP_{n-2-j(t-2)+u}$. For every $Q\in\PP_{j(t-2)-u}$, we have $\deg(A_jQ)\le (n-2-j(t-2)+u)+(j(t-2)-u)=n-2$. Hence $[T^{n-1}](A_jQ)=0$, which gives~\eqref{eq:mom}.
\qed
\end{proof}

We next use Lemma~\ref{lem:mom} to show that whenever a tuple of polynomials satisfies~\eqref{eq:largephase}, a common denominator of low degree exists for all coefficient rows.
\begin{proposition}\label{prop:den}
Fix $0<\sigma\le 1$, $M>0$, and an integer $s\ge 1$. Suppose that $t-1\ge\sigma n$ and that $P_1,\ldots,P_n\in\PP_s$ satisfy~\eqref{eq:largephase}. Then, for all sufficiently large $n$, the coefficient rows $\mathbf{b}_1,\ldots,\mathbf{b}_s$ satisfy~\eqref{eq:den} on $[n]$ with $u=O_{s,M}\left(n/\log p\right)=o(n)$.
\end{proposition}
\begin{proof}
We construct a common denominator $B$ by descending induction on $j$. Initially, set $B=1$, and $u=u_0=\left\lfloor(s2^sM+1)n/\log p\right\rfloor$.  At step $j$, where $j=s,s-1,\ldots,1$, suppose that $0\ne B\in\mathcal P_u$ satisfies~\eqref{eq:mom} for every $k>j$. We seek a nonzero polynomial $R\in\mathcal P_{(j-1)u}$ such that $BR$ satisfies~\eqref{eq:mom} for the $j$-th coefficient row with parameter $ju$. Since each update replaces $u$ by $ju$, we have $u\le s!u_0=o(n)$ throughout the induction. So $u\le t-2$ for sufficiently large $n$.
	
Let $\mathbf{Y}=(Y_0,\ldots,Y_{j-1})$ be uniformly distributed on $\mathcal P_{t-2}^{\,j}$. By the independence of $Y_0,\ldots,Y_{j-1}$, the definition of $C$, and~\eqref{eq:largephase}, we have
\begin{equation}\label{eq:phase-copies}
\begin{aligned}
	&\left|\mathbb E_{\mathbf{Y}}\ep\left(\sum_{m=0}^{j-1}\sum_{i=1}^n P_i(Y_m(\alpha_i))\right)\right| =\prod_{m=0}^{j-1}\left|\mathbb E_{Y_m}\ep\left(\sum_{i=1}^n P_i(Y_m(\alpha_i))\right)\right|\\ &\quad=\left|\mathbb E_{\mathbf{X}\in C}\ep\left(\sum_{i=1}^n P_i(X_i)\right)\right|^j\ge e^{-jMn}.
\end{aligned}
\end{equation}
To apply Lemma~\ref{lem:diff}, we construct the $j$ difference directions as follows. Independently of $\mathbf{Y}$, choose $S_0,\ldots,S_{j-1}\in\mathcal P_{t-2-u},\ H_1,\ldots,H_{j-1}\in\mathcal P_u$
independently and uniformly. Define
\[
\begin{aligned}
	\mathbf{h}_1&=(BS_0,BS_1,\ldots,BS_{j-1}),\\ \mathbf{h}_{\ell+1}&=\bigl(\underbrace{H_\ell,\ldots,H_\ell}_{\ell},\underbrace{T^{t-2-u}H_\ell,\ldots,T^{t-2-u}H_\ell}_{j-\ell}\bigr),\qquad 1\le\ell<j.
\end{aligned}
\]
As each direction is a linear image of a separate collection
of independent uniform random polynomials, the directions
$\mathbf h_1,\ldots,\mathbf h_j$ are independent and uniformly
distributed on their respective subspaces of
$\mathcal P_{t-2}^j$.

We now compute the $j$-fold difference of
$\sum_{m=0}^{j-1}\sum_{i=1}^n P_i(Y_m(\alpha_i))$
along the directions $\mathbf{h}_1,\ldots,\mathbf{h}_j$.  Expanding each $P_i$ and using the linearity of the difference, we obtain
\[
\begin{aligned}
 \Delta_{\mathbf{h}_1}\left(\sum_{m=0}^{j-1}\sum_{i=1}^n P_i(Y_m(\alpha_i))\right) &=\Delta_{\mathbf{h}_1}\left(\sum_{m=0}^{j-1}\sum_{i=1}^n \sum_{k=0}^sb_{k,i}Y_m(\alpha_i)^k\right)\\
 &=\sum_{k=0}^s\sum_{m=0}^{j-1}\Delta_{\mathbf{h}_1}\left(\sum_{i=1}^n b_{k,i}Y_m(\alpha_i)^k\right).
\end{aligned}
\]
For $k>j$ and each $0\le m\leq j-1$, we have
\[
\begin{aligned}
	&\Delta_{\mathbf{h}_1}\left(\sum_{i=1}^n b_{k,i}Y_m(\alpha_i)^k\right) =\sum_{i=1}^nb_{k,i}\left[\bigl(Y_m(\alpha_i)+B(\alpha_i)S_m(\alpha_i)\bigr)^k-Y_m(\alpha_i)^k\right]\\&\quad =\sum_{i=1}^nb_{k,i}\left[B(\alpha_i)\left(S_m(\alpha_i)\sum_{\ell=0}^{k-1}(Y_m(\alpha_i)+B(\alpha_i)S_m(\alpha_i))^{k-1-\ell}Y_m(\alpha_i)^{\ell}\right)\right]\\ &\quad:=\sum_{i=1}^n b_{k,i}B(\alpha_i)Q_{k,m}(\alpha_i)
	=0,
\end{aligned}
\]
where $\deg Q_{k,m}\leq (t-2-u)+(t-2)(k-1-\ell)+\ell(t-2)=k(t-2)-u$, so the last equality follows from the induction hypothesis~\eqref{eq:mom}. For $k<j$, all terms vanish after $j$ differences. For $k=j$, applying~\eqref{eq:lead} with the chosen difference directions gives
\[
\begin{aligned}
	&\Delta_{\mathbf{h}_j}\cdots\Delta_{\mathbf{h}_1}\left(\sum_{m=0}^{j-1}\sum_{i=1}^nP_i(Y_m(\alpha_i))\right) =j!\sum_{i=1}^nb_{j,i}\sum_{m=0}^{j-1}\prod_{\ell=1}^j(\mathbf{h}_\ell)_m(\alpha_i)\\ &\quad=j!\sum_{i=1}^nb_{j,i}\sum_{m=0}^{j-1}B(\alpha_i)S_m(\alpha_i)\alpha_i^{m(t-2-u)}\prod_{\ell=1}^{j-1}H_\ell(\alpha_i)\\ &\quad=j!\sum_{i=1}^nb_{j,i}B(\alpha_i)\left(\prod_{\ell=1}^{j-1}H_\ell(\alpha_i)\right)\left(\sum_{m=0}^{j-1}\alpha_i^{m(t-2-u)}S_m(\alpha_i)\right).
\end{aligned}
\]
Let $R=\prod_{\ell=1}^{j-1}H_\ell$ and $Q=\sum_{m=0}^{j-1}T^{m(t-2-u)}S_m$. Observe that $Q$ is uniformly distributed on $\mathcal P_{j(t-2)-ju}$ and is independent of $R$. Applying~\eqref{eq:iterate} of Lemma~\ref{lem:diff}
together with~\eqref{eq:phase-copies} and the above
computation, we obtain
\begin{align*}
	e^{-j2^jMn} &\le\left|\mathbb{E}_{\mathbf{Y}}\ep\left(\sum_{m=0}^{j-1}\sum_{i=1}^n P_i(Y_m(\alpha_i))\right)\right|^{2^j}\\ &\le\mathbb{E}_{\mathbf{Y},\mathbf{h}_1,\ldots,\mathbf{h}_j}\ep\left(\Delta_{\mathbf{h}_j}\cdots\Delta_{\mathbf{h}_1}\left(\sum_{m=0}^{j-1}\sum_{i=1}^n P_i(Y_m(\alpha_i))\right)\right)\\ &=\mathbb{E}_R\mathbb E_{Q\in\mathcal P_{j(t-2)-ju}}\ep\left(j!\sum_{i=1}^n b_{j,i}B(\alpha_i)R(\alpha_i)Q(\alpha_i)\right)\\ &=\Pr_R\left(\sum_{i=1}^n b_{j,i}B(\alpha_i)R(\alpha_i)Q(\alpha_i)=0\quad\text{for all }Q\in\mathcal P_{j(t-2)-ju}\right)
\end{align*}
where the last equality follows from the orthogonality of additive characters. On the other hand, since $u\ge u_0$, the union bound gives
\[
	\Pr(R=0)
	\le \sum_{\ell=1}^{j-1}\Pr(H_\ell=0)
	=(j-1)p^{-(u+1)}
	\le (j-1)e^{-(s2^sM+1)n}
	<e^{-j2^jMn}
\]
for sufficiently large $n$.
Hence we can choose a nonzero polynomial $R$ satisfying
the above condition.

We now replace $(B,u)$ by $(BR,ju)$. Since $\deg R\le (j-1)u$, we have $\deg(BR)\le ju$. Thus $BR$ satisfies~\eqref{eq:mom} for the $j$-th coefficient row with parameter $ju$. Moreover, for every $k>j$ and $Q\in\mathcal P_{k(t-2)-ju}$, we have $\deg(RQ)\le (j-1)u+k(t-2)-ju=k(t-2)-u$. Hence, applying the induction hypothesis to $RQ$, we obtain $\sum_{i=1}^n b_{k,i}B(\alpha_i)R(\alpha_i)Q(\alpha_i)=0$. Thus, the update preserves \eqref{eq:mom} for all higher coefficient rows. This completes the induction step. 

After processing all $s$ coefficient rows, we obtain a common nonzero polynomial $B$ satisfying~\eqref{eq:mom} for every $1\le j\le s$, with $u=s!\,u_0=O_{s,M}\left(n/\log p\right)=o(n)$. Lemma~\ref{lem:mom} then gives the common-denominator condition~\eqref{eq:den} on $[n]$, as desired. 
\qed
\end{proof}

\subsection{Counting rows from short lists}\label{sec:count}
We now bound the number of coefficient rows satisfying \eqref{eq:den} when each entry belongs to a prescribed list of size at most $L$. Counting the choices for the entries $b_{j,i}$ separately gives only the bound $L^n$. Since there are $p^u$ monic polynomials of degree $u$, enumerating the possible denominators may also lead to an exponential bound. To obtain the desired bound $e^{o(n)}$, we count the distinct rational functions $A_j/B$ arising from~\eqref{eq:den} directly.

We say that a reduced rational function $U/V\in\mathbb F_p(T)$, with $\gcd(U,V)=1$ and $V\ne0$, hits a list $S_i\subseteq\mathbb F_p$ at $i$ if
\[
V(\alpha_i)\ne0
\qquad\text{and}\qquad
\frac{U(\alpha_i)}{V(\alpha_i)}\in S_i.
\]

\begin{theorem}[{\cite[Theorem~1.1]{jeronimo}}]\label{thm:list}
Fix an integer $L\ge 1$ and a constant $0<\gamma<1$. For sufficiently large $n$ and any prime $p\ge n$, let $\alpha_1,\ldots,\alpha_n\in\mathbb F_p$ be pairwise distinct, and let $S_i\subseteq\mathbb F_p$ satisfy $|S_i|\le L$ for every $i\in[n]$. Then, for any integer $1\le k\le(1-\gamma)n$, at most $n^{O_{\gamma,L}(1)}$ polynomials $P\in\mathcal P_{k-1}$ satisfy
\[
\bigl|\{i\in[n]\mid P(\alpha_i)\in S_i\}\bigr|\ge k+\lceil\gamma n\rceil.
\]
\end{theorem}

We next use Theorem~\ref{thm:list} to bound the number of coefficient rows satisfying~\eqref{eq:den}.

\begin{lemma}\label{lem:row}
Fix $0<\sigma\le 1$ and integers $j,L\ge 1$. Let $u=u(n)$ be a nonnegative integer with $u=o(n)$. Let $I\subseteq[n]$ and, for each $i\in I$, fix a list $S_i\subseteq\mathbb F_p$. Suppose that
\[
t-1\ge\sigma n,\qquad
|I|\ge\left(1-\frac{\sigma}{10}\right)n,\qquad
|S_i|\le L\quad(i\in I).
\]
Then at most $e^{o(n)}$ distinct coefficient rows $\mathbf{b}_j|_I=(b_{j,i})_{i\in I}\in\prod_{i\in I}S_i$ satisfy~\eqref{eq:den} on $I$ with parameter $u$.
\end{lemma}

\begin{proof}
For each such coefficient row, choose $A_j$ and $B$ as in~\eqref{eq:den}, and write $A_j/B$ in lowest terms as $U/V$, with $V$ monic. Let $J=\{i\in I:B(\alpha_i)\neq 0\}$. Since $\deg B\le u$, we have $|J|\ge |I|-u$. For every $i\in J$, we have
\[
\frac{U(\alpha_i)}{V(\alpha_i)}=\frac{A_j(\alpha_i)}{B(\alpha_i)}=\lambda_i b_{j,i}\in\lambda_i S_i.
\]
Moreover,
\[
\deg U\le n-2-j(t-2)+u\le n-t+1+u,\qquad \deg V\le u.
\]
Fix $J$, and let $\mathcal R$ be the set of distinct rational functions $U/V$ arising in this way. Write $M=|\mathcal R|$. We show that $M\le e^{o(n)}$ uniformly in $J$.
	
Fix an integer $r\ge 2$. For each ordered tuple $(R_1,\ldots,R_r)\in\mathcal R^r$, write $R_\ell=U_\ell/V_\ell$ and $F=\sum_{\ell=1}^r R_\ell=P/Q$ in lowest terms, with $Q$ monic. Then
\[
\deg P\le n-t+1+u+(r-1)u=n-t+1+ru,\qquad \deg Q\le ru.
\]
Set $k=n-t+2ru+2$. Since $u=o(n)$, for sufficiently large $n$ we have
\begin{equation}\label{eq:list-gap}
 \begin{aligned}
	|J|-k&\ge|I|-u-n+t-2ru-2
	\ge-\frac{\sigma n}{10}+\sigma n-(2r+1)u-1\\
	&=\frac{9\sigma n}{10}-(2r+1)u-1
	\ge\frac{\sigma n}{2}.
 \end{aligned}
\end{equation}
Suppose that two such rational functions $F_1=P_1/Q_1$ and $F_2=P_2/Q_2$ agree on $J$. Then $(P_1Q_2-P_2Q_1)(\alpha_i)=0,\ i\in J$. Since
\[
\deg(P_1Q_2-P_2Q_1)\le (n-t+1+ru)+ru=k-1<|J|,
\]
we have $P_1Q_2-P_2Q_1\equiv 0$, and hence $F_1=F_2$.
Thus $F$ is uniquely determined by its values on $J$. For each $i\in J$, since $R_\ell(\alpha_i)\in\lambda_i S_i$ for every $\ell\in[r]$, we can write
\[
F(\alpha_i)=\sum_{\ell=1}^r R_\ell(\alpha_i)
=\sum_{a\in\lambda_i S_i}m_a a,
\]
where $m_a$ denotes the number of occurrences of $a$ among $R_1(\alpha_i),\ldots,R_r(\alpha_i)$. Since $0\le m_a\le r$ and $|\lambda_i S_i|\le L$, there are at most $(r+1)^L$ possible values of $F(\alpha_i)$. Consequently, there are at most $(r+1)^{Ln}$ possibilities for $F$.

Let $G_\ell$ be the monic denominator of $QR_\ell$ in lowest terms. Since $QR_\ell=QU_\ell/V_\ell$, we have $G_\ell\mid V_\ell$. On the other hand, since $\sum_{h=1}^r QR_h=P$, we have
\[
QR_\ell
=P-\sum_{h\ne\ell}QR_h
=P-\sum_{h\ne\ell}\frac{QU_h}{V_h}.
\]
Writing the right-hand side over the common denominator $\prod_{h\ne\ell}V_h$, we obtain $G_\ell\mid\prod_{h\ne\ell}V_h$. 
Define
\[
\mathcal G=
\left\{
G\in\mathbb F_p[T]\text{ monic}\mid
\left|\left\{\frac{U}{V}\in\mathcal R:G\mid V\right\}\right|
\ge\frac{M}{2r\cdot 2^{(r-1)u}}
\right\}.
\]
We first count in two ways the pairs $(G,R)$ such that
$G\in\mathcal G$ and $G$ divides the denominator of $R$,
where $R$ ranges over the $M$ rational functions.
For each fixed $G\in\mathcal G$, there are at least
$M/(2r\cdot 2^{(r-1)u})$ choices for $R$ by the definition
of $\mathcal G$. On the other hand, for each fixed $R$,
its denominator has degree at most $u$ and hence at most
$2^u$ monic divisors. Double counting gives
\[
|\mathcal G|\cdot\frac{M}{2r\cdot 2^{(r-1)u}}
\le M2^u,\]
and hence
$|\mathcal G|\le 2r\cdot 2^{ru}$. Now fix $\ell\in[r]$ and all $R_h$ with $h\ne\ell$.
As $G_\ell$ is a monic divisor of $\prod_{h\ne\ell}V_h$ and
\[
\deg\left(\prod_{h\ne\ell}V_h\right)
=\sum_{h\ne\ell}\deg V_h
\le (r-1)u,
\]
there are at most $2^{(r-1)u}$ possible values of $G_\ell$.
For each such value $G\notin\mathcal G$, the condition
$G_\ell=G$ implies $G\mid V_\ell$. By the definition of
$\mathcal G$, fewer than $M/(2r\cdot 2^{(r-1)u})$ choices
of $R_\ell$ satisfy this divisibility condition.
Thus the number of choices of $R_\ell$ for which
$G_\ell\notin\mathcal G$ is at most
\[
2^{(r-1)u}\cdot\frac{M}{2r\cdot 2^{(r-1)u}}
=\frac{M}{2r}.
\]

Taking into account the $M^{r-1}$ choices of the remaining
$r-1$ rational functions, at most
$
M^{r-1}\cdot M/(2r)=M^r/(2r)$
ordered tuples satisfy $G_\ell\notin\mathcal G$
for a fixed $\ell\in[r]$.
By the union bound, the number of ordered tuples
for which $G_\ell\notin\mathcal G$ for at least one
$\ell\in[r]$ is at most
\[
\sum_{\ell=1}^r\frac{M^r}{2r}
=\frac{M^r}{2}.
\]
Consequently, at least $M^r/2$ ordered tuples satisfy
$G_\ell\in\mathcal G$ for every $\ell\in[r]$.

For fixed $F$ and $G_\ell$, the polynomial $QG_\ell R_\ell$ has degree at most $n-t+1+(r+1)u\le k-1$. Define $S_i'=Q(\alpha_i)G_\ell(\alpha_i)\lambda_i S_i,\ i\in J$ and take the lists outside $J$ to be empty. Then $|S_i'|\le L$ for every $i\in[n]$. By~\eqref{eq:list-gap} and Theorem~\ref{thm:list} with $\gamma=\sigma/2$, we obtain at most $n^{O_{\sigma,L}(1)}$ possibilities for each $R_\ell$. Grouping these tuples according to $F$ and $(G_1,\ldots,G_r)$, we have at most $(r+1)^{Ln}$ choices for $F$ and $|\mathcal G|^r$ choices for $(G_1,\ldots,G_r)$. For each such choice, the preceding list recovery bound gives at most $n^{O_{\sigma,L}(r)}$ possibilities for $(R_1,\ldots,R_r)$. Hence
\[
\frac{M^r}{2}
\le (r+1)^{Ln}|\mathcal G|^r n^{O_{\sigma,L}(r)}
\le (r+1)^{Ln}(2r\cdot 2^{ru})^r
n^{O_{\sigma,L}(r)}.
\]
Taking logarithms and using $u=o(n)$, we obtain
\[
\frac{\log M}{n}
\le \frac{L\log(r+1)}{r}+o(1).
\]
Since $r$ is arbitrary, letting $n\to\infty$ and then $r\to\infty$ gives $M\le e^{o(n)}$.
	
Finally, for fixed $J$ and $U/V$, the entries $b_{j,i}$ are uniquely determined for $i\in J$, while each entry on $I\setminus J$ has at most $L$ possible values. Hence, by~\eqref{eq:entropy}, the total number of such coefficient rows is at most
\[
e^{o(n)}\sum_{v=0}^u\binom{n}{v}L^v
\le e^{o(n)}\exp\left(nH\left(\frac{u}{n}\right)+u\log L\right)
=e^{o(n)}.
\]\qed
\end{proof}

\begin{proof}[Proposition~\ref{prop:tuples}]
By Proposition~\ref{prop:den} and Lemma~\ref{lem:row} with $I=[n]$, each coefficient row $\mathbf{b}_j$ has at most $e^{o(n)}$ possibilities. Since $s$ is fixed and $b_{0,i}=0$ by normalization, there are at most $(e^{o(n)})^s=e^{o(n)}$ admissible tuples.
\qed
\end{proof}

\section{Recovering Phases from Correlated Differences}\label{sec:integration}

In this section, we will show how correlations of~$f_i(x+h_i)\overline{g_i(x)}$ with polynomial phases of degree at most~$r_0$ yield correlations of~$f_i$ with phases of degree at most~$r_0+1$ for all but at most~$\xi n$ indices~$i$.

\subsection{Local frequencies and a common weight}

For a map~$\phi\colon\F\to\F$, define its additive defect~$\delta\phi(x,y)=\phi(x)+\phi(y)-\phi(x+y)$ and let~$\mathcal E_\phi=\{\delta\phi(x,y)\mid x,y\in\F\}$ be the image of~$\delta\phi$. We say that the graph of~$\phi$ is \emph{covered by~$L$ parallel lines} if there exists a slope~$a\in\F$ such that~$|\{\phi(x)-ax\mid x\in\F\}|\le L$. To prove Lemma~\ref{lem:integrate}, we require the following two lemmas, whose proofs are left to Appendix~\ref{app:local}.

\begin{lemma}[Leading coefficients]\label{lem:graphs}
Fix an integer~$r\ge 1$ and~$0<\lambda,\rho\le 1$. There exist integers~$K,R\ge 1$, depending only on~$r,\lambda,\rho$, such that for all sufficiently large primes~$p$ and all~$f,g\colon\F\to\CC$ with~$|f|,|g|\le 1$, there exist at most~$K$ maps~$\phi\colon\F\to\F$ with~$|\mathcal E_\phi|\le R$ and an exceptional set~$D_0\subseteq\F$ of size at most~$\rho p$ with the following property. For each~$h\in\F\setminus D_0$, if a polynomial~$P\in\F[x]$ of degree at most~$r$ satisfies
\begin{equation*}
 \abs{\E_x f(x+h)\overline{g(x)}\ep(-P(x))}\ge\lambda\,,
\end{equation*}
then~$[x^r]P=\phi(h)$ for some~$\phi$.
\end{lemma}

\begin{lemma}[Four-point test]\label{lem:four}
Fix an integer~$R\ge 1$ and~$0<\eta<1$. There exist positive integers~$q,L_1$, depending only on~$R,\eta$, such that for all sufficiently large primes~$p$ and every~$\phi\colon\F\to\F$ with~$|\mathcal E_\phi|\le R$, the following holds. For independent uniform~$x_1,x_2,x_3\in\F$, set
\begin{equation}\label{eq:four}
 x_4=x_3+q(x_1-x_2)~\text{and}~
 Z=q\phi(x_1)-q\phi(x_2)+\phi(x_3)-\phi(x_4)\,.
\end{equation}
Then~$Z$ takes at most~$R^{2q}$ distinct values. Moreover, if~$\max_{z\in\F}\Pr(Z=z)>\eta$, then the graph of~$\phi$ is covered by~$L_1$ parallel lines.
\end{lemma}
The same weight~$q$ works for every map~$\phi$. Hence we can use it in all coordinates and keep~$\mathbf{h}^{(4)}=\mathbf{h}^{(3)}+q(\mathbf{h}^{(1)}-\mathbf{h}^{(2)})$ in the subspace containing the first three vectors.

\subsection{Integration on a subcode}

Let~$W\le C$ be a subspace of dimension~$w$ whose coordinate projection onto every subset of at most~$w$ positions is surjective. Since the preimages of a surjective linear map are cosets of equal size, any~$w$ coordinates of a uniformly random~$\mathbf{h}\in W$ are independent and uniform on~$\F$. For~$\mathcal H\subseteq W$, set~$\Pr_W(\mathcal H)=|\mathcal H|/|W|$.

\begin{lemma}\label{lem:integrate}
Fix~$0<\sigma\le 1$, $A,\xi>0$, and an integer~$r_0\ge 0$. Suppose~$w\ge\sigma n$, $\Pr_W(\mathcal H)\ge e^{-An}$, and~$f_i,g_i\colon\F\to\CC$ satisfy~$|f_i|,|g_i|\le 1$. Initially, let~$I=[n]$. Assume that for every~$\mathbf{h}\in\mathcal H$, there exist polynomials~$P_{\mathbf{h},i}\in\F[x]$ of degree at most~$r_0$ satisfying
\begin{equation}\label{eq:corr}
 \prod_{i\in I}\abs{\E_x f_i(x+h_i)\overline{g_i(x)}\ep(-P_{\mathbf{h},i}(x))}
 \ge e^{-An}\,,
\end{equation}
whose nonconstant coefficient rows satisfy~\eqref{eq:den} for~$C$ with parameter~$u\le u_*$, where~$u_*=o(n)$ is a nonnegative integer independent of~$\mathbf{h}\in\mathcal H$. Then there exists~$\delta=\delta(\sigma,A,r_0,\xi)>0$ such that for all sufficiently large~$n$,
\begin{equation*}
 \abs{\{i\in[n]\mid\beta_{r_0+1}(f_i)<\delta\}}\le\xi n\,.
\end{equation*}
\end{lemma}

\begin{proof}
Let~$A_{\mathrm{init}}$ denote the initial value of~$A$. Keep~$C$ and~$W$ fixed and choose~$0<\eps<\sigma/4$ with~$3r_0\eps\le\min\{\sigma/10,\xi/2\}$. If~$r_0=0$, we proceed directly to the final step. For~$r=r_0,r_0-1,\ldots,1$, the following conditions hold at the start of round~$r$.
\begin{itemize}
\item The retained set~$I\subseteq[n]$ satisfies~$|[n]\setminus I|\le 3(r_0-r)\eps n$.
\item The set~$\mathcal H\subseteq W$ satisfies~$\Pr_W(\mathcal H)\ge e^{-An}$, where the current exponent~$A$ depends only on the initial parameters and the round index.
\item For each~$i\in I$, we have~$|f_i|,|g_i|\le 1$, and~$f_i$ equals the original~$f_i$ multiplied by a fixed phase~$\ep(-V_i)$ of degree at most~$r_0+1$.
\item For each~$\mathbf{h}\in\mathcal H$, the polynomials~$P_{\mathbf{h},i}$ ($i\in I$) have degree at most~$r$ and satisfy~\eqref{eq:corr} on~$I$. Their nonconstant rows~$b_{j,i}(\mathbf{h})=[x^j]P_{\mathbf{h},i}$ ($1\le j\le r$) satisfy~\eqref{eq:den} on~$I$ with parameter at most~$u_r:=2^{r_0-r}u_*$.
\end{itemize}

We first restrict~$\mathcal H$ and~$I$ so that, for each retained coordinate~$i$, the coefficient~$b_{r,i}(\mathbf{h})$ of~$x^r$ depends only on~$h_i$.
Fix~$0<\lambda<1$ with~$\lambda^\eps<e^{-A}$. For~$\mathbf{h}\in\mathcal H$, let~$m_{\mathbf h}$ be the number of factors in~\eqref{eq:corr} whose modulus is below~$\lambda$. Since all other factors have modulus at most~$1$, we have~$e^{-An}\le\lambda^{m_{\mathbf h}}$. As~$\lambda^{\eps n}<e^{-An}$ and~$0<\lambda<1$, it follows that~$m_{\mathbf h}<\eps n$.

Choose~$0<\rho<1$ with~$\log 2+(\eps/2)\log\rho<-A-1$, and apply Lemma~\ref{lem:graphs} with~$(r,\lambda,\rho)$ to each current pair~$(f_i,g_i)$. Then there exist common integers~$K,R$ and an exceptional set~$D_i\subseteq\F$ of size at most~$\rho p$ and at most~$K$ maps of defect at most~$R$ for each~$i\in I$.

Sample~$\mathbf{h}$ uniformly from~$W$ and set~$m=\lfloor\eps n\rfloor$. If~$h_i\in D_i$ for more than~$\eps n$ indices~$i\in I$, choose a subset~$T\subseteq I$ of size~$m$ such that~$h_i\in D_i$ for all~$i\in T$. Since~$\eps n/2\le m\le\eps n<\sigma n\le w$ for sufficiently large~$n$, the coordinates of~$\mathbf{h}|_T$ are independent and uniform on~$\F$ for each fixed~$T$. Thus the probability that all these coordinates lie in their respective exceptional sets is at most~$\rho^m$. A union bound over~$T$ gives
\begin{equation*}
 \Pr\nolimits_W\bigl(\abs{\{i\in I\mid h_i\in D_i\}}>\eps n\bigr)
 \le\binom nm\rho^m\le 2^n\rho^{\eps n/2}
 <e^{-(A+1)n}<\tfrac12 e^{-An}\,.
\end{equation*}
Removing these elements from~$\mathcal H$ leaves a subset~$\mathcal H'\subseteq\mathcal H$ with~$\Pr_W(\mathcal H')\ge\frac12 e^{-An}$.

For each~$\mathbf{h}\in\mathcal H'$ and~$i\in I$, mark~$i$ as deleted if either its correlation in~\eqref{eq:corr} is below~$\lambda$ or~$h_i\in D_i$. On the other hand, for each unmarked~$i$, Lemma~\ref{lem:graphs} allows us to record one of the at most~$K$ maps that gives~$b_{r,i}(\mathbf{h})$ at~$h_i$. There are at most~$(K+1)^{|I|}\le(K+1)^n$ possible records across~$I$. Choose a largest class~$\mathcal H_0\subseteq\mathcal H'$ of elements with the same record. This record determines a common retained set~$I'\subseteq I$ and one map~$\phi_i$ for each~$i\in I'$ such that
\begin{equation}\label{eq:class}
 b_{r,i}(\mathbf{h})=\phi_i(h_i)\quad(\mathbf{h}\in\mathcal H_0,\ i\in I'),\quad
 \Pr\nolimits_W(\mathcal H_0)\ge\frac{e^{-An}}{2(K+1)^n}\ge e^{-A_1 n}\,,
\end{equation}
where~$A_1=A+\log(2(K+1))$. Rename~$I'$ to~$I$. Removing at most~$2\eps n$ factors of modulus at most~$1$ preserves~\eqref{eq:corr}.

We now use the four-point test to show that, for all but at most~$\eps n$ indices~$i\in I$, the graph of~$\phi_i$ can be covered by a bounded number of parallel lines.
Choose~$0<\eta<1$ with~$(\eps/2)\log(1/\eta)>4A_1+1$, and apply Lemma~\ref{lem:four} with~$(R,\eta)$ to obtain~$q,L_1$. Sample independent uniform~$\mathbf{h}^{(1)},\mathbf{h}^{(2)},\mathbf{h}^{(3)}\in W$ and set~$\mathbf{h}^{(4)}=\mathbf{h}^{(3)}+q(\mathbf{h}^{(1)}-\mathbf{h}^{(2)})\in W$. Putting~$\mathbf{z}=\mathbf{h}^{(3)}+q\mathbf{h}^{(1)}\in W$, the map~$(\mathbf{h}^{(1)},\mathbf{h}^{(2)},\mathbf{h}^{(3)})\mapsto(\mathbf{h}^{(1)},\mathbf{h}^{(2)},\mathbf{z})$ is a bijection of~$W^3$ satisfying~$\mathbf{h}^{(3)}=\mathbf{z}-q\mathbf{h}^{(1)}$ and~$\mathbf{h}^{(4)}=\mathbf{z}-q\mathbf{h}^{(2)}$. Conditioned on~$\mathbf{z}$, the events~$\{\mathbf{h}^{(1)},\mathbf{z}-q\mathbf{h}^{(1)}\in\mathcal H_0\}$ and~$\{\mathbf{h}^{(2)},\mathbf{z}-q\mathbf{h}^{(2)}\in\mathcal H_0\}$ are independent and identically distributed. By the Cauchy--Schwarz inequality, we have
\begin{align}
 \Pr\bigl(\mathbf{h}^{(1)},\mathbf{h}^{(2)},\mathbf{h}^{(3)},\mathbf{h}^{(4)}\in\mathcal H_0\bigr)
 &=\E_{\mathbf{z}\in W}\bigl(\E_{\mathbf{h}\in W}\ind_{\mathcal H_0}(\mathbf{h})\ind_{\mathcal H_0}(\mathbf{z}-q\mathbf{h})\bigr)^2\notag\\
 &\ge\bigl(\E_{\mathbf{z},\mathbf{h}\in W}\ind_{\mathcal H_0}(\mathbf{h})\ind_{\mathcal H_0}(\mathbf{z}-q\mathbf{h})\bigr)^2
 \notag\\
 &=\Pr\nolimits_W(\mathcal H_0)^4\,,\label{eq:density}
\end{align}
where the last equality holds because~$\mathbf{z}-q\mathbf{h}$ is uniform on~$W$ for every fixed~$\mathbf{h}$.

For each~$i\in I$, form~$Z_i$ via~\eqref{eq:four} with~$x_j=h_i^{(j)}$ and~$\phi=\phi_i$. By Lemma~\ref{lem:four}, each~$Z_i$ takes values in a fixed list of size at most~$R^{2q}$. On the event~$E=\{\mathbf{h}^{(1)},\ldots,\mathbf{h}^{(4)}\in\mathcal H_0\}$, equation~\eqref{eq:class} expresses~$\mathbf{Z}=(Z_i)_{i\in I}$ as the linear combination with weights~$(q,-q,1,-1)$ of four row-$r$ vectors. Taking the product of the four denominators as a common denominator shows that~$\mathbf{Z}$ satisfies~\eqref{eq:den} on~$I$ with parameter at most~$4u_r$. Since~$t-1\ge w\ge\sigma n$ and~$|[n]\setminus I|\le 3r_0\eps n\le\sigma n/10$, Lemma~\ref{lem:row} implies that at most~$e^{o(n)}$ distinct vectors~$\mathbf{Z}$ can occur on~$E$.

Suppose for contradiction that more than~$\eps n$ coordinates~$i\in I$ fail to have a cover of~$\phi_i$ by~$L_1$ parallel lines, and let~$T\subseteq I$ consist of~$m=\lfloor\eps n\rfloor\le w$ such coordinates. Since~$\mathbf{h}^{(1)},\mathbf{h}^{(2)},\mathbf{h}^{(3)}$ are independent and each projects uniformly onto~$\F^T$, the triples~$(h_i^{(1)},h_i^{(2)},h_i^{(3)})_{i\in T}$ are independent and uniform on~$(\F^3)^T$, so the coordinates of~$\mathbf{Z}|_T$ are mutually independent. By Lemma~\ref{lem:four}, $\Pr(Z_i=z_i)\le\eta$ for every~$i\in T$ and every~$z_i\in\F$. A union bound over the at most~$e^{o(n)}$ vectors~$\mathbf{z}$ that can occur on~$E$, combined with~\eqref{eq:class} and~\eqref{eq:density}, yields
\begin{align*}
 e^{-4A_1 n}&\le \Pr\nolimits_W(\mathcal H_0)^4\le\Pr(E)
 \le\sum_{\mathbf{z}}\Pr(\mathbf{Z}|_T=\mathbf{z}|_T)
 \le e^{o(n)}\eta^m\\
 &\le\exp\bigl(o(n)-(\eps n/2)\log(1/\eta)\bigr)
 <e^{-4A_1 n}\,,
\end{align*}
a contradiction.

We remove from~$I$ the coordinates for which no such cover exists. In total, we remove at most~$3\eps n$ coordinates in this round. For each remaining~$i\in I$, choose a slope~$a_i\in\F$ for which~$\phi_i(x)-a_i x$ takes at most~$L_1$ values. Recording the vector of intercepts~$(\phi_i(h_i)-a_i h_i)_{i\in I}$ partitions~$\mathcal H_0$ into at most~$L_1^{|I|}\le L_1^n$ classes. Let~$\mathcal H_1\subseteq\mathcal H_0$ be a largest class. Then~$\Pr_W(\mathcal H_1)\ge \Pr\nolimits_W(\mathcal H_0) L_1^{-n}\ge e^{-A'n}$ with~$A'=A_1+\log L_1$, and there exist fixed intercepts~$c_i\in\F$ such that
\begin{equation*}
 b_{r,i}(\mathbf{h})=a_i h_i+c_i\qquad(\mathbf{h}\in\mathcal H_1,\ i\in I)\,.
\end{equation*}

We now use the affine dependence of~$b_{r,i}(\mathbf{h})$ on~$h_i$ to cancel the term of degree~$r$ while preserving the correlations in~\eqref{eq:corr}. Fix any~$\mathbf{h}^0\in\mathcal H_1$, put~$\mathbf{v}=\mathbf{h}-\mathbf{h}^0\in W$ and~$P_{0,i}=P_{\mathbf{h}^0,i}$, and define
$$Q_i(x)=\frac{a_i }{r+1}x^{r+1}.$$
By the binomial theorem,
\begin{equation*}
 Q_i(x+v_i)-Q_i(x)
 =a_i v_i x^r+\sum_{\ell=0}^{r-1}\frac{1}{r+1}\binom{r+1}{\ell}a_i v_i^{r+1-\ell}x^\ell\,.
\end{equation*}
Since~$[x^r](P_{\mathbf{h},i}-P_{0,i})=b_{r,i}(\mathbf{h})-b_{r,i}(\mathbf{h}^0)=a_i v_i$, the leading term cancels in
\begin{equation}\label{eq:drop}
 P'_{\mathbf{h},i}(x)=P_{\mathbf{h},i}(x)-P_{0,i}(x)-Q_i(x+v_i)+Q_i(x)\,,
\end{equation}
so~$\deg P'_{\mathbf{h},i}\le r-1$. Define the modified functions
\begin{equation*}
 f'_i(y)=f_i(y)\ep\bigl(-Q_i(y-h_i^0)\bigr)~~\text{and}~~
 g'_i(x)=g_i(x)\ep\bigl(P_{0,i}(x)-Q_i(x)\bigr)\,.
\end{equation*}
Since~$x+h_i-h_i^0=x+v_i$, the phase exponents combine to~$-Q_i(x+v_i)-P_{0,i}(x)+Q_i(x)-P'_{\mathbf{h},i}(x)=-P_{\mathbf{h},i}(x)$, giving
\begin{equation*}
 f'_i(x+h_i)\overline{g'_i(x)}\ep(-P'_{\mathbf{h},i}(x))
 =f_i(x+h_i)\overline{g_i(x)}\ep(-P_{\mathbf{h},i}(x))\,.
\end{equation*}

For~$1\le j\le r$, set~$\Delta b_{j,i}=b_{j,i}(\mathbf{h})-b_{j,i}(\mathbf{h}^0)$. Since~$\Delta b_{r,i}=a_i v_i$, we have~$a_i v_i^{r+1-\ell}=\Delta b_{r,i}v_i^{r-\ell}$ for every~$1\le\ell<r$. Comparing the coefficients of~$x^\ell$ on both sides of~\eqref{eq:drop}, we obtain
\begin{equation}\label{eq:lowerrow}
 [x^\ell]P'_{\mathbf{h},i}
 =\Delta b_{\ell,i}-\frac{1}{r+1}\binom{r+1}{\ell}\Delta b_{r,i}\,v_i^{r-\ell}
 \qquad(1\le\ell<r)\,.
\end{equation}
Thus, we can verify~\eqref{eq:den} for the new coefficient rows without establishing~\eqref{eq:den} separately for the vector of slopes~$(a_i)_{i\in I}$.

Fix~$\mathbf{h}\in\mathcal H_1$. Subtracting the identities for~$\mathbf{h}$ and~$\mathbf{h}^0$ over the common denominator~$B_{\mathbf{h}} B_{\mathbf{h}^0}$ gives~\eqref{eq:den} for every difference row~$(\Delta b_{j,i})_{i\in I}$ with parameter~$2u_r$. For~$1\le\ell<r$, this covers the first term in~\eqref{eq:lowerrow}. Since~$\mathbf{v}=\mathbf{h}-\mathbf{h}^0\in W\le C$, write~$\mathbf{v}=\ev(H)$ with~$H\in\PP_{t-2}$. For the second term, multiplying the numerator of the $r$th difference row by~$H^{r-\ell}$ increases its degree by at most~$(r-\ell)(t-2)$, giving the required bound~$n-2-\ell(t-2)+2u_r$. Both terms share the same denominator, so we need only combine their numerators. Thus the new rows satisfy~\eqref{eq:den} with parameter~$u_{r-1}=2u_r$.

We now proceed to round~$r-1$ with~$A'\ge A$, $\mathcal H_1$, $f'_i$, $g'_i$, and~$P'_{\mathbf{h},i}$. After~$r_0$ rounds, at most~$3r_0\eps n\le\xi n/2$ positions have been removed, and the final exponent~$A$ depends only on~$(\sigma,A_{\mathrm{init}},r_0,\xi)$.

At degree~$r=0$, the phases~$P_{\mathbf{h},i}$ are constant, so each factor in~\eqref{eq:corr} equals~$|K_{f_i,g_i}(h_i)|$. Denote the final data by~$I,\mathcal H,A,f_i,g_i$. Set~$\mu=\min\{\sigma,\xi\}$ and~$\delta=\exp(-(8A+4)/\mu)$. Suppose more than~$\xi n/2$ coordinates in~$I$ satisfy~$\beta_1(f_i)<\delta$, and select a subset~$J\subseteq I$ of size~$\lfloor\mu n/3\rfloor$ among them. Since~$\mu n/4\le |J|\le\mu n/3<\sigma n\le w$ for sufficiently large~$n$, the coordinates of~$\mathbf{h}|_J$ are independent and uniform on~$\F$. Combining the density and correlation bounds with~$|K_{f_i,g_i}|\le 1$ and~\eqref{eq:cross} gives
\begin{align*}
 e^{-2An}
 &\le\E_{\mathbf{h}\in W}\ind_{\mathcal H}(\mathbf{h})\prod_{i\in I}|K_{f_i,g_i}(h_i)|\\
 &\le\E_{\mathbf{h}\in W}\prod_{i\in J}|K_{f_i,g_i}(h_i)|
 =\prod_{i\in J}\E_v|K_{f_i,g_i}(v)|
 \le\delta^{|J|}\le e^{-(2A+1)n}\,,
\end{align*}
a contradiction. Thus the set
\begin{equation*}
 B_{\mathrm{exc}}=\{i\in I\mid\beta_1(f_i^{\mathrm{final}})<\delta\}
\end{equation*}
has size at most~$\xi n/2$. For each~$i\in I$, we have~$f_i^{\mathrm{final}}=f_i^{\mathrm{init}}\ep(-V_i)$ with~$\deg V_i\le r_0+1$. For every~$u\in\F$, we therefore have~$\widehat{f_i^{\mathrm{final}}}(ux)=\widehat{f_i^{\mathrm{init}}}(ux+V_i(x))$. Since~$\deg(ux+V_i(x))\le r_0+1$, it follows that
\begin{equation*}
 \beta_{r_0+1}(f_i^{\mathrm{init}})\ge\beta_1(f_i^{\mathrm{final}})\qquad(i\in I).
\end{equation*}
All exceptions lie in~$([n]\setminus I)\cup B_{\mathrm{exc}}$, whose size is at most~$\xi n/2+\xi n/2=\xi n$.\qed
\end{proof}

\section{Proof of the Product Inverse Theorem}\label{sec:inverse}
\begin{proof}[Theorem~\ref{thm:inverse}]
We prove it by induction on~$k\ge2$. We first average over shifts that
vanish on a prescribed set of coordinates. This reduces the product
to one of differences on a projected code whose rate is high enough
for induction when~$k\ge3$. We then approximate the differences by
polynomial phase sums. Once we have bounded the number of error
factors, a second average over shifts keeps these factors fixed
and allows us to remove them.

Let $\eps=\tfrac14\min\{\sigma-1/k,\zeta\}$ and $N=n-\lfloor n/k\rfloor$. Fix any~$R\subseteq[n]$ of size~$N$ and let~$S=[n]\setminus R$.
The projected Reed--Solomon code~$C|_R$ has dimension~$\min\{t-1,N\}$.
For~$k=2$, we have~$t-1\ge N$ and hence~$C|_R=\F^R$.
For~$k\ge3$ and
~$n$ sufficiently large,
\[
 \frac{t-1}{N}\ge
 \frac{(1/k+4\eps)n}{(1-1/k)n+1}
 \ge\frac1{k-1}+\eps,
\]
as required to apply the induction hypothesis at level~$k-1$.

Let~$\mathbf Y$ and~$\mathbf h$ be independent and uniform on~$C$ and
$W=\{\mathbf w\in C\mid\mathbf w|_S=0\}$, respectively. Define
$F_{i,h}(x)=f_i(x+h)\overline{f_i(x)}$. For~$i\in S$, the factor
$f_i(Y_i+h_i)=f_i(Y_i)$ has modulus at most one.
Applying~\eqref{eq:diff} under the hypothesis of~\eqref{eq:inverse} gives
\begin{align}
 e^{-2Mn}
 &\le\left|\E_{\mathbf Y}\prod_{i=1}^n f_i(Y_i)\right|^2
 \le\E_{\mathbf Y}
 \left|\E_{\mathbf h}\prod_{i=1}^n f_i(Y_i+h_i)\right|^2
 \notag\\
 &\le\E_{\mathbf Y}
 \left|\E_{\mathbf h}\prod_{i\in R}f_i(Y_i+h_i)\right|^2
 =\E_{\mathbf Y,\mathbf h}
 \prod_{i\in R}F_{i,h_i}(Y_i)\,.\label{eq:raise}
\end{align}

Next we show that the expansion of~\eqref{eq:raise} contains a term
with a large average and few error factors.
For each~$i\in R$ and~$h\in\F$, write
$F_{i,h}=g_{i,h}+2E_{i,h}$. 

When~$k=2$, take
\[
 g_{i,h}(x)=\E_z F_{i,h}(z)=\widehat F_{i,h}(0)\ep(0).
\]
Thus~$\E_x E_{i,h}(x)=0$, and the single constant phase suffices.

Set~$M'=4M+\log 3$. When~$k\ge3$, let~$\delta'>0$ and~$N_0'$ be the correlation and
length thresholds given by the induction hypothesis with
$(k-1,1/(k-1)+\eps,4M+\log 3,\eps)$ in place of~$(k,\sigma,M,\zeta)$.
Since~$N\ge n/2$, the length requirement~$N\ge N_0'$ holds for all sufficiently large~$n$. Applying Lemma~\ref{lem:approx} to~$F_{i,h}$ with~$s=k-2$
and~$\eta=\delta'$ gives an approximant~$g_{i,h}$ for which
\[
 \beta_{k-2}(E_{i,h})=\tfrac12\beta_{k-2}(F_{i,h}-g_{i,h})
 \le\delta'/2.
\]

In both cases, $|g_{i,h}|,|E_{i,h}|\le1$, and~$g_{i,h}$ is a linear
combination of at most~$L$ phases of degree at most~$k-2$, where
$L=1$ for~$k=2$ and~$L=L(k-2,\delta')$ otherwise. The coefficient of
each phase~$\ep(Q)$ has modulus at most~$|\widehat F_{i,h}(Q)|$.

Expanding~\eqref{eq:raise} and grouping terms according to the set~$J$
of coordinates at which we select~$2E_{i,h_i}$ gives
\[
 e^{-2Mn}\le
 \left|\sum_{J\subseteq R}2^{|J|}
 \E_{\mathbf Y,\mathbf h}
 \prod_{i\in J}E_{i,h_i}(Y_i)
 \prod_{i\in R\setminus J}g_{i,h_i}(Y_i)\right|.
\]
Since~$\sum_{J\subseteq R}2^{|J|}=3^N$,
the triangle inequality
gives a fixed~$J\subseteq R$ with~$I=R\setminus J$, such that
\begin{equation}\label{eq:fixed}
 \left|\E_{\mathbf Y,\mathbf h}
 \prod_{i\in J}E_{i,h_i}(Y_i)
 \prod_{i\in I}g_{i,h_i}(Y_i)\right|
 \ge 3^{-N}e^{-2Mn}\ge e^{-M'N}\,.
\end{equation}

We claim that~$|J|\le\eps N$. For each fixed~$\mathbf h$,
the restriction~$\mathbf Y|_R$ is uniform on~$C|_R$.
If~$k=2$, the coordinates of
$\mathbf Y|_R$ are independent and uniform. For every fixed~$\mathbf h$,
a single mean-zero factor~$E_{i,h_i}(Y_i)$ would make the average
over~$\mathbf Y$ vanish. Hence~\eqref{eq:fixed} forces~$J=\varnothing$.

Suppose now that~$k\ge3$. For each~$\mathbf h\in W$, let
$u_{i,\mathbf h}=E_{i,h_i}$ for~$i\in J$ and
$u_{i,\mathbf h}=g_{i,h_i}$ for~$i\in I$. By~\eqref{eq:fixed}
and the triangle inequality, some~$\mathbf h^*\in W$ satisfies
\[
 \left|\E_{\mathbf Y}\prod_{i\in R}u_{i,\mathbf h^*}(Y_i)\right|
 \ge e^{-M'N}.
\]
Since~$|u_{i,\mathbf h^*}|\le1$ and~$C|_R$ has rate at least
$\tfrac1{k-1}+\eps$, we can apply the induction hypothesis at
level~$k-1$ to these functions on~$C|_R$. This gives
\[
 \bigl|\{i\in R\mid\beta_{k-2}(u_{i,\mathbf h^*})<\delta'\}\bigr|\le\eps N.
\]
For each~$i\in J$, we have
\[
 \beta_{k-2}(u_{i,\mathbf h^*})=\beta_{k-2}(E_{i,h_i^*})
 \le\delta'/2<\delta'.
\]
Hence~$J$ is contained in the exceptional set above, and~$|J|\le\eps N$.

We now remove the error factors from~\eqref{eq:fixed} by averaging
over shifts that leave both $Y_i$ and $h_i$ unchanged for every $i\in J$. With~$T=S\cup J$, we use the subcode
\[
 W'=\{\mathbf w\in W\mid\mathbf w|_J=0\}
    =\{\mathbf w\in C\mid\mathbf w|_T=0\}.
\]
Let~$j:=|J|$ and~$m:=|I|=N-j\ge N/2$. Since~$j\le\eps N$,
\[
 t-1-|T|\ge(\sigma-1/k)n-j\ge3\eps n.
\]
By Lemma~\ref{lem:fiber} with the coordinates on~$T$ fixed at zero,
the words in~$W'$ are precisely the evaluations of~$M_TQ$, where
$M_T(x)=\prod_{\ell\in T}(x-\alpha_\ell)$ and~$\deg Q\le t-2-|T|$.
We can therefore parametrize~$W'$ by the Reed--Solomon code
\[
 D=C(\boldsymbol\alpha|_I,t-1-|T|).
\]
For~$\mathbf X=(Q(\alpha_i))_{i\in I}\in D$, define
$B\mathbf X=\ev(M_TQ)$. This gives a linear isomorphism
$B:D\to W'$ with
\[
 (B\mathbf X)_i=
 \begin{cases}
 b_iX_i,&i\in I,\\
 0,&i\in T,
 \end{cases}
 \qquad b_i=M_T(\alpha_i)\ne0\quad(i\in I).
\]

Let~$(\mathbf X,\mathbf v)$ be uniform on~$D\times D$ and independent
of~$(\mathbf Y,\mathbf h)$. For fixed~$\mathbf X,\mathbf v$,
the translation
\[
 (\mathbf Y,\mathbf h)\longmapsto
 (\mathbf Y+B\mathbf X,\mathbf h+B\mathbf v)
\]
is a bijection of~$C\times W$ since~$W'\subseteq W\subseteq C$.
Both shifts vanish on~$J$, so the product
$H(\mathbf Y,\mathbf h)=\prod_{i\in J}E_{i,h_i}(Y_i)$
is unchanged and can be taken outside the average over~$\mathbf X,\mathbf v$.
Averaging the translated expression in~\eqref{eq:fixed} gives
\begin{align*}
 e^{-M'N}
 &\le\left|\E_{\mathbf Y,\mathbf h}H(\mathbf Y,\mathbf h)
 \E_{\mathbf X,\mathbf v}
 \prod_{i\in I}g_{i,h_i+b_iv_i}(Y_i+b_iX_i)\right|\\
 &\le\E_{\mathbf Y,\mathbf h}
 \left|\E_{\mathbf X,\mathbf v}
 \prod_{i\in I}g_{i,h_i+b_iv_i}(Y_i+b_iX_i)\right|,
\end{align*}
where the last step uses~$|H|\le1$.
Thus there exist~$\mathbf c\in C$ and~$\mathbf w\in W$ such that
\begin{equation}\label{eq:lambda}
 \left|\E_{\mathbf v\in D}Z_{\mathbf v}\right|
 \ge e^{-M'N},\qquad
 Z_{\mathbf v}=\E_{\mathbf X\in D}
 \prod_{i\in I}g_{i,w_i+b_iv_i}(c_i+b_iX_i)\,.
\end{equation}

Let~$\lambda=e^{-M'N}/2$ and
$\mathcal H=\{\mathbf v\in D:|Z_{\mathbf v}|\ge\lambda\}$.
Since~$|Z_{\mathbf v}|\le1$, it follows from~\eqref{eq:lambda} that $2\lambda\le\E_{\mathbf v}|Z_{\mathbf v}|
 \le\lambda+\Pr_D(\mathcal H)$. Thus~$\Pr_D(\mathcal H)\ge\lambda$.

Fix~$\mathbf v\in\mathcal H$. Each of the~$m$ factors in~$Z_{\mathbf v}$
is a sum of at most~$L$ weighted phases, so the expansion contains at
most~$L^m$ terms. Thus, there exists a term of modulus at least
\[
 \frac{\lambda}{L^m}=\frac{e^{-M'N}}{2L^m}
 \ge\frac{e^{-2M'm}}{(2L)^m}=e^{-Am},
 \qquad A=2M'+\log(2L).
\]
Denote the phase selected from the $i$th
factor by~$\ep(Q_i)$ and its coefficient by~$\gamma_i$.
With~$P_i(x)=Q_i(c_i+b_ix)$, the selected term is
\begin{equation}\label{eq:jointchoice}
 \left(\prod_{i\in I}\gamma_i\right)
 \E_{\mathbf X\in D}\ep\left(\sum_{i\in I}P_i(X_i)\right).
\end{equation}
The coefficient bound gives
$|\gamma_i|\le|\widehat F_{i,w_i+b_iv_i}(Q_i)|\le1$,
and the phase average has modulus at most one. Since the product
in~\eqref{eq:jointchoice} has modulus at least~$e^{-Am}$,
we obtain
\[
 \prod_{i\in I}|\gamma_i|\ge e^{-Am},
 \qquad
 \left|\E_{\mathbf X\in D}\ep\left(\sum_{i\in I}P_i(X_i)\right)\right|
 \ge e^{-Am}.
\]

We use these two bounds to verify the hypotheses of
Lemma~\ref{lem:integrate} for the same tuple~$(P_i)_{i\in I}$.
To verify the correlation condition~\eqref{eq:corr}, define
\[
 \phi_i(x)=f_i(c_i+w_i+b_ix),\qquad
 \psi_i(x)=f_i(c_i+b_ix).
\]
These functions are independent of the choice of~$\mathbf v$.
Since~$b_i\ne0$, the substitution~$z=c_i+b_ix$ gives
\begin{align*}
 |\gamma_i|
 \le|\widehat F_{i,w_i+b_iv_i}(Q_i)|=\left|\E_x\phi_i(x+v_i)\overline{\psi_i(x)}\ep(-P_i(x))\right|.
\end{align*}
Multiplying over~$i\in I$ yields
\[
 \prod_{i\in I}\left|\E_x\phi_i(x+v_i)\overline{\psi_i(x)}
 \ep(-P_i(x))\right|\ge\prod_{i\in I}|\gamma_i|\ge e^{-Am}.
\]

The bound on the phase average gives~\eqref{eq:largephase} on~$D$. If~$k\ge3$, then~$\deg P_i\le k-2$ and
$\dim D\ge3\eps n\ge\eps m$ allow us to apply
Proposition~\ref{prop:den} with~$(\sigma,M,s)=(\eps,A,k-2)$.
Thus the nonconstant coefficient rows satisfy~\eqref{eq:den} for~$D$.
Since~$p\ge n\ge m$, there is a constant~$C_{k,A}>0$ depending only
on~$k$ and~$A$ such that
\[
 u\le C_{k,A}\frac{m}{\log p}
   \le \left\lceil C_{k,A}\frac{m}{\log m}\right\rceil=:u_*(m)=o(m)
\]
uniformly over~$R$ and~$\mathbf v\in\mathcal H$. Hence any length threshold
in Lemma~\ref{lem:integrate} that depends on the rate at which
$u_*(m)/m$ tends to zero can be chosen independently of~$R$.
For~$k=2$ there are no nonconstant rows.

By Lemma~\ref{lem:fiber}, the projection of~$D$ onto any~$\dim D$
coordinates is surjective. Moreover,
$\Pr_D(\mathcal H)\ge\lambda\ge e^{-Am}$.
We apply Lemma~\ref{lem:integrate} to~$\phi_i,\psi_i$ on~$I$,
taking~$D$ as both the evaluation code and the space of shifts,
with~$(\sigma,A,r_0,\xi)=(\eps,A,k-2,\eps)$.
By the lemma and affine invariance~\eqref{eq:beta}, all but at most
$\eps m$ indices~$i\in I$ satisfy
\[
 \beta_{k-1}(f_i)=\beta_{k-1}(\phi_i)\ge\delta.
\]
Let~$\mathcal B_\delta=\{i\in[n]:\beta_{k-1}(f_i)<\delta\}$.
Counting all indices in~$J$ as exceptional, we obtain
$|\mathcal B_\delta\cap R|\le |J|+\eps m\le2\eps N$.

The constant~$\delta$ from Lemma~\ref{lem:integrate} depends only
on~$k,\sigma,M,\zeta$. All the preceding lower bounds on $p, N, m$ also depend only on these parameters. Since~$p\ge n$ and~$N\ge m\ge n/4$,
all size requirements hold uniformly over~$R$ whenever $n$ is sufficiently large. Choose~$R$ uniformly among the $N$-element
subsets of~$[n]$. Each index belongs to~$R$ with probability~$N/n$, so
\[
 \frac{N}{n}|\mathcal B_\delta|
 =\sum_{i\in\mathcal B_\delta}\Pr(i\in R)
 =\E_R|\mathcal B_\delta\cap R|\le2\eps N.
\]
Hence~$|\mathcal B_\delta|\le2\eps n\le\zeta n$, as required.\qed
\end{proof}

\section{Proof of the Upper Bounds in the Main Theorem}
\label{sec:joint}

We first establish a cancellation estimate for finite phase expansions and then combine it with Lemma~\ref{lem:approx} and Theorem~\ref{thm:inverse} to handle arbitrary 1-bit leakage functions.

\begin{lemma}\label{lem:tensor}
Fix~$\sigma,s,L$ as in Proposition~\ref{prop:tuples} and choose~$0<\rho\le1$. Let~$t-1\ge\sigma n$ and suppose
\begin{equation*}
 \mathbf{q}_i^0(x)=\sum_{P_i\in\mathcal S_i} \mathbf{v}_{i,P_i}\ep(P_i(x)),\qquad \norm{\mathbf{v}_{i,0}}_1=1,\qquad \norm{\mathbf{v}_{i,P_i}}_1\le\rho\quad(P_i\ne 0)\,,
\end{equation*}
where each list~$\mathcal S_i$ consists of at most~$L$ normalized polynomials of degree at most~$s$ and contains~$0$. Then
\begin{equation}\label{eq:tensor}
\|\Cdiff_C(\mathbf{q}^0)\|_1\leq e^{o(n)}\rho^t.
\end{equation}
\end{lemma}
\begin{proof}
For each $\mathbf{P}=(P_1,\ldots,P_n)\in \mathcal S:=\prod_{i=1}^n\mathcal S_i$, define $J:=\mathsf{supp}(\mathbf{P})=\{i\in[n]:P_i\neq 0\}$ and $\mathcal S_J=\{\mathbf{P}\in\mathcal S: \mathsf{supp}(\mathbf{P})=J\}$. Substituting $\mathbf{q}_i^0(x)=\sum_{P_i\in\mathcal S_i} \mathbf{v}_{i,P_i}\ep(P_i(x))$ into~\eqref{eq:vector} and using the multilinearity of the tensor product, we obtain
\begin{align*}
	\Cdiff_C(\mathbf{q}^0)  &=\mathbb{E}_{\mathbf{X}}\bigotimes_{i=1}^n \mathbf{q}_i^0(X_i)-\mathbb E_{\mathbf{U}}\bigotimes_{i=1}^n \mathbf{q}_i^0(U_i)\\ &=\sum_{\mathbf{P}\in\mathcal{S}}\left(\mathbb{E}_{\mathbf{X}} \ep\left(\sum_{i=1}^n P_i(X_i)\right) -\mathbb E_{\mathbf{U}} \ep\left(\sum_{i=1}^n P_i(U_i)\right)\right) \bigotimes_{i=1}^n \mathbf{v}_{i,P_i}\\ &=\sum_{\substack{J\subseteq[n]\\|J|<t}}\sum_{\mathbf{P}\in\mathcal S_J}\left(\mathbb E_{\mathbf{X}} \ep\left(\sum_{i\in J}P_i(X_i)\right)-\mathbb E_{\mathbf{U}} \ep\left(\sum_{i\in J}P_i(U_i)\right)\right)\bigotimes_{i=1}^n \mathbf{v}_{i,P_i}\\ &\hspace{1em}+\sum_{\substack{J\subseteq[n]\\|J|\geq t}}\sum_{\mathbf{P}\in\mathcal S_J}\left(\mathbb E_{\mathbf{X}} \ep\left(\sum_{i\in J}P_i(X_i)\right)-\mathbb E_{\mathbf{U}} \ep\left(\sum_{i\in J}P_i(U_i)\right)\right)\bigotimes_{i=1}^n \mathbf{v}_{i,P_i}.
\end{align*}

If $|J|<t$, then $\mathbf{X}|_J$ and $\mathbf{U}|_J$ have the same uniform distribution by Lemma~\ref{lem:fiber}. So the first sum vanishes.
	
For the second sum, since $|J|\geq t$, \eqref{eq:l1} and $\rho\leq 1$ give
\[\left\|\bigotimes_{i=1}^n \mathbf{v}_{i,P_i}\right\|_1 =\prod_{i=1}^n\|\mathbf{v}_{i,P_i}\|_1 \leq\rho^{|J|}\leq\rho^t.\]
Applying the triangle inequality, we obtain
\begin{align*}
	\|\Cdiff_C(\mathbf{q}^0)\|_1 &\leq\rho^t\sum_{\substack{J\subseteq[n]\\|J|\geq t}}\sum_{\mathbf{P}\in\mathcal S_J}\left|\mathbb E_{\mathbf{X}} \ep\left(\sum_{i\in J}P_i(X_i)\right)-\mathbb E_{\mathbf{U}} \ep\left(\sum_{i\in J}P_i(U_i)\right)\right|\\ &\leq\rho^t\sum_{\mathbf{P}\in\mathcal S}\left|\mathbb E_{\mathbf{X}} \ep\left(\sum_{i=1}^nP_i(X_i)\right)\right|+\rho^t\sum_{\mathbf{P}\in\mathcal S}\left|\mathbb E_{\mathbf{U}} \ep\left(\sum_{i=1}^nP_i(U_i)\right)\right|.
\end{align*}
Set $M=2+\log L$. Since both $C(\boldsymbol{\alpha},t-1)$ and $C(\boldsymbol{\alpha},n)=\mathbb F_p^n$ have dimension at least $\sigma n$, Proposition~\ref{prop:tuples} applies to both sums. In each sum, at most $e^{o(n)}$ terms satisfy~\eqref{eq:largephase}, and each contributes at most $1$. Since $|\mathcal S|\leq L^n$, the remaining terms contribute at most $L^ne^{-Mn}=e^{-2n}$ in total. Therefore,
\[\|\Cdiff_C(\mathbf{q}^0)\|_1\leq 2\rho^t\bigl(e^{o(n)}+e^{-2n}\bigr)=e^{o(n)}\rho^t.\]\qed
\end{proof}

\begin{proof}[the upper bounds in Theorem~\ref{thm:main}]
Fix $0<c\leq 1$. By~\eqref{eq:aff} and the tensor representation in Section~\ref{sec:tensor}, it suffices to bound $\|\Cdiff_C(\mathbf{q})\|_1$ for $C=C(\boldsymbol{\alpha},t-1)$ and $\mathbf{q}_i=(1-f_i,f_i)$, where the coordinate functions~$f_i\colon\F\to\{0,1\}$ are arbitrary.
	
Set
\begin{equation}\label{eq:params}
	k=\lfloor 1/c\rfloor+1,\qquad \sigma=\frac{c+1/k}{2},\qquad
	s=k-1.
\end{equation}
Since $k>1/c$, we have $1/k<\sigma<c$. For sufficiently large $n$, we have $t-1\geq cn-1\geq\sigma n$. Fix an arbitrary $0<\tau<\sigma/2$. Apply Theorem~\ref{thm:inverse} with $M=2+\log 4$ and $\zeta=\tau/2$ to obtain $\delta$. Then fix $0<\eta<\delta$ and apply Lemma~\ref{lem:approx} to each $f_i$ to obtain
\[g_i(x)=\sum_{P\in\mathcal S_i}c_{i,P}\ep(P(x)),\qquad 0\leq g_i\leq 1,\qquad\beta_s(f_i-g_i)\leq\eta<\delta.\]
For $\mathbf{q}_i^0=(1-g_i,g_i)$, we have
\[\mathbf{q}_i^0(x)=(1-c_{i,0},c_{i,0})+\sum_{P\in\mathcal S_i\setminus\{0\}}(-c_{i,P},c_{i,P})\ep(P(x)).\]
Since $c_{i,0}\in[0,1]$, the constant coefficient has $\ell_1$-norm one. By~\eqref{eq:harmonic}, for sufficiently large $n$ and each $P\in\mathcal S_i\setminus\{0\}$, $\|(-c_{i,P},c_{i,P})\|_1=2|c_{i,P}|\leq\rho_p:=\kappa+\omega_s(p)<1$. Write $\mathbf{q}_i=\mathbf{q}_i^0+\mathbf{E}_i$, where $\mathbf{E}_i=\mathbf{q}_i-\mathbf{q}_i^0=(g_i-f_i,f_i-g_i)$. Since $0\leq f_i,g_i\leq 1$, each entry of $\mathbf{E}_i$ has modulus at most one and $\|\mathbf{E}_i(x)\|_1\leq 2$.

For each $J\subseteq[n]$, write $j=|J|$ and define
\[\mathbf{T}_J(\mathbf{x})
=\bigotimes_{i=1}^n\mathbf{v}_i(x_i),
\qquad
\mathbf{v}_i=
\begin{cases}
	\mathbf{E}_i, & i\in J,\\
	\mathbf{q}_i^0, & i\notin J.
\end{cases}\]
By the multilinearity of the tensor product,
\[\bigotimes_{i=1}^n\mathbf{q}_i(x_i)=\bigotimes_{i=1}^n\bigl(\mathbf{q}_i^0(x_i)+\mathbf{E}_i(x_i)\bigr)=\sum_{J\subseteq[n]}\mathbf{T}_J(\mathbf{x})=\sum_{|J|\leq\tau n}\mathbf{T}_J(\mathbf{x})+\sum_{|J|>\tau n}\mathbf{T}_J(\mathbf{x}).\]
Let $\mathbf{D}_J=\E_{\mathbf{X}}\mathbf{T}_J(\mathbf{X})-\E_{\mathbf{U}}\mathbf{T}_J(\mathbf{U})$. Substituting the above expansion into~\eqref{eq:vector} and applying the triangle inequality, we obtain
\[\norm{\Cdiff_C(\mathbf{q})}_1=\norm{\sum_{J\subseteq[n]}\mathbf{D}_J}_1\leq\sum_{|J|\leq\tau n}\norm{\mathbf{D}_J}_1+\sum_{|J|>\tau n}\norm{\mathbf{D}_J}_1.\]

\noindent\textbf{Case I: $|J|\leq\tau n$.}
Since $|J|\leq\tau n<t-1$, Lemma~\ref{lem:fiber} implies that $\mathbf{X}|_J$ and $\mathbf{U}|_J$ have the same uniform distribution on $\F^J$. We first consider $\E_{\mathbf{X}}\mathbf{T}_J(\mathbf{X})$. Writing the factors indexed by $J$ first and conditioning on $\mathbf{X}|_J=\mathbf{z}$, we obtain
\begin{align*}
	\E_{\mathbf{X}}\mathbf{T}_J(\mathbf{X})
	&=\E_{\mathbf{z}\in\F^J}\left[\E_{\mathbf{X}|_{J^c}\mid\mathbf{X}|_J=\mathbf{z}}[\mathbf{T}_J(\mathbf{X})]\right]\\
	&=\E_{\mathbf{z}\in\F^J}\left[\left(\bigotimes_{i\in J}\mathbf{E}_i(z_i)\right)\otimes\E_{\mathbf{X}|_{J^c}\mid\mathbf{X}|_J=\mathbf{z}}\bigotimes_{i\notin J}\mathbf{q}_i^0(X_i)\right].
\end{align*}
Applying the same argument to $\mathbf{U}$ and subtracting the two expressions, we have
\[\mathbf{D}_J=\E_{\mathbf{X}}\mathbf{T}_J(\mathbf{X})-\E_{\mathbf{U}}\mathbf{T}_J(\mathbf{U})=\E_{\mathbf{z}\in\F^J}\left[\left(\bigotimes_{i\in J}\mathbf{E}_i(z_i)\right)\otimes \mathbf{D}'_{\mathbf{z}}\right],\]
where
\[\mathbf{D}'_{\mathbf{z}}=\E_{\mathbf{X}|_{J^c}\mid\mathbf{X}|_J=\mathbf{z}}\bigotimes_{i\notin J}\mathbf{q}_i^0(X_i)-\E_{\mathbf{U}|_{J^c}\mid\mathbf{U}|_J=\mathbf{z}}\bigotimes_{i\notin J}\mathbf{q}_i^0(U_i).\]
By the triangle inequality and~\eqref{eq:l1},
\[\|\mathbf{D}_J\|_1\leq\E_{\mathbf{z}\in\F^J}\left[\left(\prod_{i\in J}\|\mathbf{E}_i(z_i)\|_1\right)\|\mathbf{D}'_{\mathbf{z}}\|_1\right]\leq 2^{|J|}\max_{\mathbf{z}}\|\mathbf{D}'_{\mathbf{z}}\|_1.\]

By Lemma~\ref{lem:fiber}, conditioned on $\mathbf{X}|_J=\mathbf{z}$, the remaining coordinates have the form
\[X_i=\phi_i(X_i')=P_{\mathbf{z}}(\alpha_i)+M_J(\alpha_i)X_i',\qquad i\notin J,\]
where $\mathbf{X}'$ is uniform on the Reed--Solomon code $C'$ of length $n-|J|$ and dimension $t-1-|J|$ on the remaining evaluation points. Hence
\[\mathbf{D}'_{\mathbf{z}}=\Cdiff_{C'}(\widetilde{\mathbf{q}}^{\,0}),
\qquad
\widetilde{\mathbf{q}}_i^0(x')=\mathbf{q}_i^0(\phi_i(x')).\]
Substituting~$\phi_i(X_i')$ for~$X_i$ and normalizing replaces each polynomial~$P(x)$ and its coefficient~$\mathbf{v}_{i,P}$ by
\begin{equation*}
 P(\phi_i(x'))-P(\phi_i(0))
 \qquad\text{and}\qquad
 \ep(P(\phi_i(0)))\mathbf{v}_{i,P}\,,
\end{equation*}
respectively. Thus the degrees, list sizes and coefficient norms are preserved. Moreover, the residual rate satisfies
\[\frac{t-1-|J|}{n-|J|}\geq\frac{\sigma n-\tau n}{n}=\sigma-\tau>\frac{\sigma}{2}.\]
Applying Lemma~\ref{lem:tensor} with rate bound $\sigma/2$, we obtain, uniformly in $J$ and $\mathbf{z}$,
\[\norm{\mathbf{D}_{\mathbf{z}}'}_1=\norm{\Cdiff_{C'}(\widetilde{\mathbf{q}}^0)}_1\leq e^{o(n)}\rho_p^{t-|J|}.\]
Recall from Lemma~\ref{lem:approx} that $\omega_s(p)\to 0$ as $p\to\infty$.  Hence
\[\rho_p^{t-|J|}=\kappa^{t-|J|}\left(1+\frac{\omega_s(p)}{\kappa}\right)^{t-|J|}\leq\kappa^{t-|J|}\exp\left(\frac{(t-|J|)\omega_s(p)}{\kappa}\right)=\kappa^{t-|J|}e^{o(n)}.
\]
Consequently,
\begin{equation}\label{eq:few}
	\norm{\mathbf{D}_J}_1
	\leq 2^{|J|}e^{o(n)}\rho_p^{t-|J|}
	\leq e^{o(n)}\kappa^t(2/\kappa)^{|J|}.
\end{equation}	
\noindent\textbf{Case II:} $|J|>\tau n$. Fix such a set $J$ and $\mathbf{y}\in\{0,1\}^n$. By the definition of the tensor product, we have
\[(\mathbf{T}_J(\mathbf{x}))_{\mathbf{y}}=\prod_{i=1}^n h_i(x_i),\qquad
h_i(x)=
\begin{cases}
	(\mathbf{E}_i(x))_{y_i}, & i\in J,\\
	(\mathbf{q}_i^0(x))_{y_i}, & i\notin J.
\end{cases}
\]
It follows that
\[(\mathbf{D}_J)_{\mathbf{y}}=\E_{\mathbf{X}}(\mathbf{T}_J(\mathbf{X}))_{\mathbf{y}}-\E_{\mathbf{U}}(\mathbf{T}_J(\mathbf{U}))_{\mathbf{y}}=\E_{\mathbf{X}}\prod_{i=1}^n h_i(X_i)-\E_{\mathbf{U}}\prod_{i=1}^n h_i(U_i).\]
Since $0\leq f_i,g_i\leq 1$, we have $|h_i|\leq 1$ for every $i\in[n]$. Moreover, for each $i\in J$, we have $h_i=\pm(f_i-g_i)$, and hence
\[\beta_{k-1}(h_i)=\beta_{k-1}(\pm(f_i-g_i))=\beta_s(f_i-g_i)\leq\eta<\delta.\]
Since $|J|>\tau n>\zeta n$, more than $\zeta n$ coordinates satisfy $\beta_{k-1}(h_i)<\delta$. Both $C(\boldsymbol{\alpha},t-1)$ and $C(\boldsymbol{\alpha},n)=\F^n$ have rate at least $\sigma>1/k$. Thus the contrapositive of Theorem~\ref{thm:inverse} gives
\[\left|\E_{\mathbf{X}}\prod_{i=1}^n h_i(X_i)\right|\leq e^{-Mn},
\qquad
\left|\E_{\mathbf{U}}\prod_{i=1}^n h_i(U_i)\right|\leq e^{-Mn}.\]
Consequently, recalling that $M=2+\log 4$, we obtain
\begin{equation}\label{eq:many}
	\sum_{|J|>\tau n}\|\mathbf{D}_J\|_1
	=\sum_{|J|>\tau n}\sum_{\mathbf{y}\in\{0,1\}^n}|(\mathbf{D}_J)_{\mathbf{y}}| \leq2^n\cdot2^n\cdot 2e^{-Mn}
	=2e^{-2n}.
\end{equation}

Using~\eqref{eq:few} and~\eqref{eq:many} together with the binomial estimate~\eqref{eq:entropy}, we have
\begin{equation}
\begin{aligned}
	2\SD(\mathbf{f}(\mathbf{X}),\mathbf{f}(\mathbf{U}))
	&=\|\Cdiff_C(\mathbf{q})\|_1
	\leq \sum_{|J|\leq\tau n}\|\mathbf{D}_J\|_1+\sum_{|J|>\tau n}\|\mathbf{D}_J\|_1\\
	&\leq e^{o(n)}\kappa^t\sum_{j\leq\tau n}\binom{n}{j}\left(\frac{2}{\kappa}\right)^{j}+2e^{-2n}\\
	&\leq e^{o(n)}\kappa^t\left(\frac{2}{\kappa}\right)^{\tau n}\sum_{j\leq\tau n}\binom{n}{j}+2e^{-2n}\\ &\leq\kappa^t\exp\left(n\left[H(\tau)+\tau\log\frac{2}{\kappa}\right]+o(n)\right)+2e^{-2n}.\label{eq:combined}
\end{aligned}
\end{equation}
As $t\leq n$ and $e^{-2}<\kappa<1$, we have $e^{-2n}/\kappa^t\leq(e^{-2}/\kappa)^n\to 0$, so the second term in~\eqref{eq:combined} can be absorbed into the first term. Since the above estimate holds uniformly for every fixed $0<\tau<\sigma/2$ and $H(\tau)+\tau\log(2/\kappa)\to 0$ as $\tau\downarrow 0$, we obtain
\[\SD(\mathbf{f}(\mathbf{X}),\mathbf{f}(\mathbf{U}))\leq\kappa^t e^{o(n)}.\]
This proves the upper bound in~\eqref{eq:sharpU}. The upper bound in~\eqref{eq:sharpAB} then follows from~\eqref{eq:triangle}.\qed
\end{proof}

\par\medskip
\pdfbookmark[1]{Acknowledgment}{acknowledgment}
{\centering\scshape Acknowledgment\par}
\nobreak\smallskip
\indent The authors used ChatGPT (\mbox{GPT-6.2 Sol} and \mbox{GPT-6.3 Astra}) and  \mbox{Gemini Neon} as interactive research assistants. The models were used to explore proof strategies, derive the pairwise lower bound, check calculations and parameter choices, review the literature, and improve the exposition. The authors directed the research and made the final mathematical and editorial decisions. The authors take full responsibility for the results, proofs, references, and final manuscript.

\newpage
\bibliographystyle{splncs04}
\bibliography{references}

\clearpage
\appendix
\renewcommand{\theHsection}{appendix.\Alph{section}}
\renewcommand{\theHsubsection}{\theHsection.\arabic{subsection}}

\section{Reconstruction and the Two Lower Bounds}\label{app:lower}
\begin{proof}[the lower bounds and~\eqref{eq:logs} in Theorem~\ref{thm:main}]
Fix any $J\subseteq[n]$ of size $t$. By Lagrange interpolation at $T=0$, we have
\begin{equation}\label{eq:reconstruct}
	a=S_a(0)=\sum_{i\in J}r_iX_i^{(a)},
	\qquad
	r_i=\prod_{j\in J\setminus\{i\}}\frac{-\alpha_j}{\alpha_i-\alpha_j}\in\F^*.
\end{equation}
For $u\in\mathbb F_p\setminus\{0\}$ and $\boldsymbol{\theta}=(\theta_i)_{i\in J}\in[0,2\pi)^J$, we construct a 1-bit local leakage function $\mathbf{f}=(f_1,\ldots,f_n)$ as follows. For $i\in J$, let
\[
g_i(x)=\text{sgn}\cos\!\left(\frac{2\pi ur_ix}{p}+\theta_i\right),
\qquad
f_i(x)=\frac{1+g_i(x)}{2},
\]
where $\text{sgn}(0)=1$. For $i\notin J$, set $f_i\equiv0$. For fixed $u$ and $\boldsymbol{\theta}$, define
\[
D_{\mathbf{Y}}(\boldsymbol{\theta})
=\mathbb E_{\mathbf{X}^{(a)}}\prod_{i\in J}g_i(X_i^{(a)})-\mathbb E_{\mathbf{Y}}\prod_{i\in J}g_i(Y_i),
\]
where $\mathbf{Y}$ is either $\mathbf{U}$ or $\mathbf{X}^{(b)}$ with $b\ne a$ and $\Delta$ denotes $\Delta_{a,\mathbf{U}}$ or $\Delta_{a,b}$, respectively. Using $g_i(x)=2f_i(x)-1$ for $i\in J$ and the triangle inequality, we obtain
\[
\begin{aligned}
	|D_{\mathbf{Y}}(\boldsymbol{\theta})| &=\left|\mathbb{E}_{\mathbf{X}^{(a)}}\prod_{i\in J}(2f_i(X_i^{(a)})-1)-\mathbb E_{\mathbf{Y}}\prod_{i\in J}(2f_i(Y_i)-1)\right|\\ &=\left|\sum_{\mathbf{y}\in\{0,1\}^n}\left(\prod_{i\in J}(2y_i-1)\right)\left[\Pr(\mathbf{f}(\mathbf{X}^{(a)})=\mathbf{y})-\Pr(\mathbf{f}(\mathbf{Y})=\mathbf{y})\right]\right|\\ &\le\sum_{\mathbf{y}\in\{0,1\}^n}\left|\Pr(\mathbf{f}(\mathbf{X}^{(a)})=\mathbf{y})-\Pr(\mathbf{f}(\mathbf{Y})=\mathbf{y})\right| =2\SD\bigl(\mathbf{f}(\mathbf{X}^{(a)}),\mathbf{f}(\mathbf{Y})\bigr)
	\le 2\Delta,
\end{aligned}
\]
where the first inequality uses $|2y_i-1|=1$ for every $y_i\in\{0,1\}$.
	
Let $\theta_i$, $i\in J$, be independent and uniformly distributed on $[0,2\pi)$, and let $\Theta=\sum_{i\in J}\theta_i$. For every $y\in\mathbb R$, using the substitution $v=y+\theta_i$, Euler's formula and periodicity, we obtain
\[
\begin{aligned}
	&\mathbb E_{\theta_i}\left[\text{sgn}(\cos(y+\theta_i))e^{-\mathrm i\theta_i}\right] =\frac{1}{2\pi}\int_0^{2\pi}\text{sgn}(\cos(y+\theta_i)) e^{-\mathrm i\theta_i}\,d\theta_i\\ &=\frac{e^{\mathrm{i}y}}{2\pi}\int_{-\pi}^{\pi}\text{sgn}(\cos v)e^{-\mathrm i v}\,dv=\frac{e^{\mathrm i y}}{2\pi}\int_{-\pi}^{\pi}\text{sgn}(\cos v)(\cos v-\mathrm{i}\sin v)\,dv\\ &=\frac{e^{\mathrm{i}y}}{2\pi}\left(\int_{-\pi}^{\pi}\text{sgn}(\cos v)\cos v\,dv-\mathrm{i}\int_{-\pi}^{\pi}\text{sgn}(\cos v)\sin v\,dv\right) =\frac{e^{\mathrm{i}y}}{2\pi}\int_{-\pi}^{\pi}|\cos v|\,dv
	=\kappa e^{\mathrm i y},
\end{aligned}
\]
where we used the fact that $\text{sgn}(\cos v)\sin v$ is odd and $\kappa=2/\pi$. For fixed $\mathbf{x}$, applying the above identity with $y=2\pi ur_ix_i/p$ and using the independence of the angles $\theta_i$ give
\[
\begin{aligned}
	\mathbb E_{\boldsymbol{\theta}}\left[e^{-\mathrm i\Theta}\prod_{i\in J}g_i(x_i)\right]
	=\prod_{i\in J}\mathbb E_{\theta_i}\left[g_i(x_i)e^{-\mathrm i\theta_i}\right]
	=\prod_{i\in J}\left(\kappa\,\ep(ur_ix_i)\right) =\kappa^t\,\ep\left(u\sum_{i\in J}r_ix_i\right).
\end{aligned}
\]
By the definition of $D_{\mathbf{Y}}$, the above identity, and~\eqref{eq:reconstruct}, we have
\begin{align}
	C_{\mathbf{Y}} &:=\mathbb{E}_{\boldsymbol{\theta}}\left[D_{\mathbf{Y}}(\boldsymbol{\theta})e^{-\mathrm i\Theta}\right] =\mathbb E_{\boldsymbol{\theta}}\left[\left(\mathbb E_{\mathbf{X}^{(a)}}\prod_{i\in J}g_i(X_i^{(a)})-\mathbb E_{\mathbf{Y}}\prod_{i\in J}g_i(Y_i)\right)e^{-\mathrm i\Theta}\right]\notag\\ &=\kappa^t\left(\mathbb E_{\mathbf{X}^{(a)}}\ep\left(u\sum_{i\in J}r_iX_i^{(a)}\right)-\mathbb E_{\mathbf{Y}}\ep\left(u\sum_{i\in J}r_iY_i\right)\right)\notag\\ &=\kappa^t\left(\ep(ua)-\mathbb E_{\mathbf{Y}}\ep\left(u\sum_{i\in J}r_iY_i\right)\right).\label{eq:extract}
\end{align}
Choose $\psi\in\mathbb R$ such that $e^{\mathrm i\psi}C_{\mathbf{Y}}=|C_{\mathbf{Y}}|$. Multiplying both sides of~\eqref{eq:extract} by $e^{\mathrm i\psi}$ and taking real parts, we obtain
\[
\begin{aligned}
	|C_{\mathbf{Y}}| &=\Re\left(e^{\mathrm{i}\psi}C_{\mathbf{Y}}\right) =\Re\left(e^{\mathrm{i}\psi}\mathbb{E}_{\boldsymbol{\theta}}\left[D_{\mathbf{Y}}(\boldsymbol{\theta})e^{-\mathrm i\Theta}\right]\right) =\mathbb{E}_{\boldsymbol{\theta}}\left[D_{\mathbf{Y}}(\boldsymbol{\theta})\Re\left(e^{\mathrm i(\psi-\Theta)}\right)\right]\\ &=\mathbb{E}_{\boldsymbol{\theta}}\left[D_{\mathbf{Y}}(\boldsymbol{\theta})\cos(\psi-\Theta)\right] \le\mathbb E_{\boldsymbol{\theta}}\left[|D_{\mathbf{Y}}(\boldsymbol{\theta})|\,|\cos(\psi-\Theta)|\right]\\ &\le2\Delta\,\mathbb E_{\boldsymbol{\theta}}|\cos(\psi-\Theta)| =2\Delta\cdot\frac{1}{2\pi}\int_{-\pi}^{\pi}|\cos v|\,dv
	=2\kappa\Delta.
\end{aligned}
\]
where the last second equality follows from the fact that $\psi-\Theta$ is uniformly distributed modulo $2\pi$.
	
For $\mathbf{Y}=\mathbf{U}$, the second term in~\eqref{eq:extract} vanishes by character orthogonality. Hence
\[
\Delta_{a,\mathbf{U}}\ge\frac12\kappa^{t-1}.
\]
	
For $\mathbf{Y}=\mathbf{X}^{(b)}$, the same reconstruction formula gives $\sum_{i\in J}r_iX_i^{(b)}=b$. Since $p$ is odd and $a\ne b$, choose $u\in\mathbb F_p\setminus\{0\}$ such that $u(a-b)=(p-1)/2$ in $\mathbb F_p$. Then
\[
\begin{aligned}
	|C_{\mathbf{X}^{(b)}}|
	&=\kappa^t|\ep(ua)-\ep(ub)|
	=\kappa^t|\ep(ub+(p-1)/2)-\ep(ub)|\\ &=\kappa^t|\ep(ub)||\ep((p-1)/2)-1|
	=\kappa^t\left|e^{\mathrm i\pi(p-1)/p}-1\right|\\&=\kappa^t|e^{-\mathrm{i}\pi/p}+1|=2\kappa^t\cos\left(\frac{\pi}{2p}\right).
\end{aligned}
\]
It follows that
\[
\Delta_{a,b}\ge\kappa^{t-1}\cos\left(\frac{\pi}{2p}\right).
\]
	
Finally, since $\cos(\pi/(2p))\ge 1/2$, combining the two lower bounds with the upper bounds in Section~\ref{sec:joint} gives
\[
\frac{1}{2}\kappa^{t-1}\leq\Delta\leq2\kappa^t\mathrm{e}^{o(n)}
\]
in both cases. Taking logarithms yields $\log\Delta=t\log\kappa+o(n)$, proving~\eqref{eq:logs}.\qed
\end{proof}

\section{Approximation by Bounded Phase Sums}\label{app:approx}

\subsection{A bound on the number of large correlations}\label{app:approx-count}

The following lemma is an approximate form of Bessel's inequality.

\begin{lemma}\label{lem:bessel}
Let~$P_1,\ldots,P_\ell\in\F[x]$ be distinct normalized polynomials of degree at most~$s$, with~$p>s$. For every~$f\colon\F\to\CC$,
\begin{equation*}
 \sum_{j=1}^\ell|\widehat f(P_j)|^2
 \le\bigl(1+(\ell-1)\mu_s(p)\bigr)\E|f|^2\,.
\end{equation*}
In particular, fix~$s\ge 1$ and~$0<\theta\le 1$. For all sufficiently large~$p$, any function~$f$ with~$|f|\le 1$ has strictly fewer than~$\lceil 2/\theta^2\rceil$ normalized polynomials~$P$ of degree at most~$s$ satisfying~$|\widehat f(P)|\ge\theta$.
\end{lemma}
\begin{proof}
Set~$a_j=\widehat f(P_j)$, $V=\sum_{j=1}^\ell a_j\ep(P_j)$, and~$S=\sum_{j=1}^\ell|a_j|^2$. Then
\begin{equation*}
 \langle f,V\rangle=\sum_{j=1}^\ell\overline{a_j}\langle f,\ep(P_j)\rangle=S\,.
\end{equation*}
In the expansion of $\E|V|^2$, the diagonal terms sum to $S$. Using \eqref{eq:weyl} to bound the off-diagonal inner products yields
\begin{align*}
 \E|V|^2
 &\le S+\mu_s(p)\sum_{j\ne k}|a_j||a_k|\\
 &=S+\mu_s(p)\biggl[\biggl(\sum_{j=1}^\ell|a_j|\biggr)^2-S\biggr]\\
 &\le\bigl(1+(\ell-1)\mu_s(p)\bigr)S\,,
\end{align*}
where the last inequality follows from~$(\sum_j|a_j|)^2\le\ell S$. By the Cauchy--Schwarz inequality, we have
\begin{equation*}
 S^2=|\langle f,V\rangle|^2
 \le\E|f|^2\,\E|V|^2
 \le\bigl(1+(\ell-1)\mu_s(p)\bigr)S\,\E|f|^2\,.
\end{equation*}
If~$S>0$, divide by~$S$ to obtain the first assertion. If~$S=0$, the assertion is immediate.

For the second assertion, suppose we could select~$\ell=\lceil 2/\theta^2\rceil$ distinct normalized polynomials with~$|\widehat f(P_j)|\ge\theta$. Since~$\mu_s(p)\to0$ and~$\ell$ is fixed, we have~$\mu_s(p)<1/\ell$ for all sufficiently large~$p$. The first assertion and~$|f|\le1$ would then give
\begin{equation*}
 2\le\ell\theta^2\le S\le 1+(\ell-1)\mu_s(p)<2\,,
\end{equation*}
a contradiction.\qed
\end{proof}

\subsection{A positive averaging kernel}\label{app:approx-kernel}

Keeping the phases with large correlations gives a short sum, but such a sum can exceed~$1$ in modulus. For a bit function, we also need the approximant to take values in~$[0,1]$, so that~$(1-g,g)$ is a probability vector. In the next proof, we enforce both bounds by averaging~$f$ against a nonnegative kernel. The choice of kernel will also ensure that each coefficient of~$g$ is bounded in modulus by the corresponding correlation of~$f$.

\begin{proof}[Lemma~\ref{lem:approx}, bound~\eqref{eq:approx}]
Set~$\theta=\min\{\eta/10,1/10\}$ and~$\ell_{\max}=\lceil 2/\theta^2\rceil$. List all normalized polynomials of degree at most~$s$ satisfying~$|\widehat f(P)|\ge\theta$ as~$P_1,\ldots,P_\ell$. By Lemma~\ref{lem:bessel}, $\ell<\ell_{\max}$ for all sufficiently large~$p$.

We first construct a kernel from a nonempty set~$\mathcal A$ of normalized polynomials of degree at most~$s$. Define the kernel by
\begin{equation*}
 K(x,y)=\frac{1}{|\mathcal A|}\abs{\sum_{Q\in\mathcal A}\ep\bigl(Q(x)-Q(y)\bigr)}^2.
\end{equation*}
Expanding the square pairs each~$Q\in\mathcal A$ with every~$Q'\in\mathcal A$, so the phases are indexed by the differences~$P=Q-Q'$. For a fixed~$P$, the possible values of~$Q$ are precisely the elements of~$\mathcal A\cap(\mathcal A+P)$. Thus, with~$\mathcal S=\mathcal A-\mathcal A$,
\begin{equation*}
 K(x,y)=\sum_{P\in\mathcal S}w_P\ep\bigl(P(x)-P(y)\bigr),
 \qquad w_P=\frac{|\mathcal A\cap(\mathcal A+P)|}{|\mathcal A|}\,.
\end{equation*}
Thus~$0\in\mathcal S$, $w_0=1$, $0\le w_P\le1$ and $w_P=0$ for~$P\notin\mathcal S$. Averaging against~$f$ gives
\begin{align*}
 \E_y K(x,y)f(y)
 &=\sum_{P\in\mathcal S}w_P\ep(P(x))\E_y f(y)\ep(-P(y))\\
 &=\sum_{P\in\mathcal S}w_P\widehat f(P)\ep(P(x))\,.
\end{align*}
To preserve the large correlations while keeping the sum short, we need to find a set~$\mathcal A$ of bounded size with~$w_{P_j}\ge1-\theta$ for every~$j\in[\ell]$. This ensures that each coefficient~$w_{P_j}\widehat f(P_j)$ differs from~$\widehat f(P_j)$ by at most~$\theta$.

We will choose~$\mathcal A$ from a nested family in which two consecutive sets differ in size by a factor of at most~$1+\theta$.
For each integer~$R\ge0$, define
\begin{equation*}
 \mathcal A_R=\biggl\{\sum_{j=1}^\ell v_jP_j\ \biggm|\ v_j\in\mathbb Z,\ |v_j|\le R\biggr\}\,,
\end{equation*}
counting each distinct polynomial once and taking~$\mathcal A_R=\{0\}$ if~$\ell=0$. Adding~$P_j$ increases~$v_j$ by one, so both~$\mathcal A_R$ and~$\mathcal A_R+P_j$ lie in~$\mathcal A_{R+1}$. Since translation preserves cardinality, inclusion--exclusion gives
\begin{align*}
 |\mathcal A_R\cap(\mathcal A_R+P_j)|
 &=2|\mathcal A_R|-|\mathcal A_R\cup(\mathcal A_R+P_j)|\\
 &\ge 2|\mathcal A_R|-|\mathcal A_{R+1}|\,.
\end{align*}
Thus a single~$R$ satisfying
\begin{equation*}
 |\mathcal A_{R+1}|\le(1+\theta)|\mathcal A_R|
\end{equation*}
gives~$|\mathcal A_R\cap(\mathcal A_R+P_j)|\ge(1-\theta)|\mathcal A_R|$ for every~$j\in[\ell]$.

To find such an~$R$, choose an integer~$N=N(\theta)\ge1$ with~$(1+\theta)^N>(2N+1)^{\ell_{\max}}$. If~$|\mathcal A_{R+1}|>(1+\theta)|\mathcal A_R|$ for every~$0\le R<N$, then iterating from~$|\mathcal A_0|=1$ would give
\begin{equation*}
 |\mathcal A_N|>(1+\theta)^N>(2N+1)^{\ell_{\max}}\,,
\end{equation*}
contrary to~$|\mathcal A_N|\le(2N+1)^\ell$. We may therefore choose such an~$R<N$ and set~$\mathcal A=\mathcal A_R$. Dividing the intersection bound by~$|\mathcal A|$ gives~$w_{P_j}\ge1-\theta$ for every~$j\in[\ell]$. Moreover,
\begin{equation*}
 |\mathcal S|\le|\mathcal A|^2\le (2N+1)^{2\ell_{\max}}=:L\,.
\end{equation*}

We next normalize~$K$ so that averaging against it preserves the bound~$|f|\le1$.
Since~$K(x,y)\ge0$ and~$|f|\le1$, we have
\begin{equation*}
 \abs{\E_y K(x,y)f(y)}\le \E_y K(x,y)|f(y)|\le \E_y K(x,y)\,.
\end{equation*}
Since~$w_0=1$ and every nonzero~$P\in\mathcal S$ is nonconstant, the expansion of~$K$ and~\eqref{eq:weyl} give, for every~$x\in\F$,
\begin{equation*}
 \abs{\E_y K(x,y)-1}
 \le\sum_{\substack{P\in\mathcal S\\P\ne0}}
 w_P\abs{\E_y\ep(-P(y))}
 \le(L-1)\mu_s(p)\,.
\end{equation*}
Thus we set $Z=\max\bigl\{1,\;\max_{x\in\F}\E_y K(x,y)\bigr\}$, and then define the approximant by
\begin{equation*}
 g(x)=\frac1Z\E_y K(x,y)f(y)\,.
\end{equation*}
By construction, $|g(x)|\le Z^{-1}\E_y K(x,y)\le1$. If~$0\le f\le1$, the nonnegativity of~$K$ also gives~$g(x)\ge0$.

Since~$Z$ is independent of~$x$, dividing the expansion of~$\E_y K(x,y)f(y)$ by~$Z$ simply rescales each coefficient. We obtain
\begin{equation*}
 g(x)=\sum_{P\in\mathcal S}\frac{w_P}{Z}\widehat f(P)\ep(P(x))
     =\sum_{P\in\mathcal S}c_P\ep(P(x)),
 \qquad c_P=\frac{w_P}{Z}\widehat f(P)\,.
\end{equation*}
Since~$w_P/Z\in[0,1]$, we have~$|c_P|\le|\widehat f(P)|$. For~$0\le f\le1$, the identity~$w_0=1$ also gives~$c_0=\widehat f(0)/Z=\E_x f(x)/Z\in[0,1]$.

It remains to show that~$\beta_s(f-g)\le\eta$. For any normalized polynomial~$P$ of degree at most~$s$, substituting the expansion of~$g$ gives
\begin{align*}
 \widehat g(P)
 &=\E_x g(x)\ep(-P(x))\\
 &=\sum_{Q\in\mathcal S}c_Q\langle\ep(Q),\ep(P)\rangle\\
 &=\frac{w_P}{Z}\widehat f(P)
 +\sum_{\substack{Q\in\mathcal S\\Q\ne P}}
 c_Q\langle\ep(Q),\ep(P)\rangle\,.
\end{align*}
If~$P\in\mathcal S$, the term with~$Q=P$ equals~$c_P$ because~$\langle\ep(P),\ep(P)\rangle=1$. If~$P\notin\mathcal S$, there is no such term and~$w_P=0$, so the last equality still holds.

For~$Q\ne P$, the difference~$Q-P$ is nonconstant by normalization. By~\eqref{eq:weyl} and~$|c_Q|\le1$, each summand in the last line has modulus at most~$\mu_s(p)$. Summing over at most~$L$ terms and using~$1-w_P/Z=(1-w_P)+w_P(1-1/Z)$ with~$w_P|\widehat f(P)|\le1$, we obtain
\begin{align*}
 |\widehat{f-g}(P)|
 &\le (1-w_P/Z)|\widehat f(P)|+L\mu_s(p)\\
 &\le (1-w_P)|\widehat f(P)|+(1-1/Z)+L\mu_s(p)\,.
\end{align*}
If~$P=P_j$ for some~$j\in[\ell]$, then~$w_{P_j}\ge1-\theta$ and~$|\widehat f(P_j)|\le1$, so
\begin{equation*}
 (1-w_P)|\widehat f(P)|\le1-w_{P_j}\le\theta\,.
\end{equation*}
If~$P\notin\{P_1,\ldots,P_\ell\}$, then~$|\widehat f(P)|<\theta$ by the definition of the list. Since~$w_P\ge0$, in this case
\begin{equation*}
 (1-w_P)|\widehat f(P)|\le|\widehat f(P)|<\theta\,.
\end{equation*}
For the second term we have
\begin{equation*}
 1-\frac1Z=\frac{Z-1}{Z}\le Z-1\le(L-1)\mu_s(p)\,.
\end{equation*}
Combining the three bounds gives
\begin{equation*}
 |\widehat{f-g}(P)|\le\theta+(L-1)\mu_s(p)+L\mu_s(p)
 \le\theta+2L\mu_s(p)\,.
\end{equation*}
Subtracting the constant term of~$P$ does not change the modulus of the correlation, so this bound holds for all~$P$ of degree at most~$s$. Since~$\theta\le\eta/10$, $L$ is fixed, and~$\mu_s(p)\to0$, we conclude that~$\beta_s(f-g)\le\eta$ for all sufficiently large~$p$. This proves~\eqref{eq:approx}.\qed
\end{proof}

\subsection{The first harmonic of a bit}

By the coefficient bound just proved, it remains to show that~$|\widehat f(P)|\le 1/\pi+o(1)$ uniformly over~$0\le f\le1$ and all nonconstant~$P$ of degree at most~$s$.

\begin{proof}[Lemma~\ref{lem:approx}, bound~\eqref{eq:harmonic}]
Fix such~$f$ and~$P$. Write~$\ep(P(x))=e^{\ii\vartheta(x)}$ and choose~$\psi\in\mathbb R$ such that~$e^{\ii\psi}\widehat f(P)=|\widehat f(P)|$. Taking real parts and using~$0\le f(x)\le1$ gives, with~$u_+=\max\{u,0\}$,
\begin{equation*}
 |\widehat f(P)|=\E_x f(x)\cos(\psi-\vartheta(x))
 \le\E_x\bigl(\cos(\psi-\vartheta(x))\bigr)_+\,.
\end{equation*}
For every fixed nonzero integer~$\ell$, the average of~$e^{\ii\ell(\psi-\vartheta(x))}$ tends to zero by~\eqref{eq:weyl}, in agreement with its circle average. By approximating~$(\cos y)_+$ with a trigonometric polynomial, we will compare the finite average above with
\begin{equation*}
 \frac{1}{2\pi}\int_{-\pi}^{\pi}(\cos y)_+\,\dd y
 =\frac{1}{2\pi}\int_{-\pi/2}^{\pi/2}\cos y\,\dd y=\frac1\pi\,.
\end{equation*}

For each integer~$m\ge1$, let~$B_m$ be the Bernstein polynomial~\cite{bernstein12} of degree at most~$m$ for~$u\mapsto u_+$ on~$[-1,1]$. Applying the error bound for Lipschitz functions~\cite{neammanee01} to the $2$-Lipschitz function~$z\mapsto(2z-1)_+$ on~$[0,1]$ gives
\begin{equation*}
 |B_m(u)-u_+|\le 2\sqrt{\frac{z(1-z)}m}\le m^{-1/2},
 \qquad z=\frac{1+u}{2}.
\end{equation*}
For~$0\le k\le m$, the binomial theorem gives
\begin{equation*}
 \cos^k y=2^{-k}(e^{\ii y}+e^{-\ii y})^k
 =2^{-k}\sum_{j=0}^k\binom{k}{j}e^{\ii(k-2j)y}.
\end{equation*}
Since~$|k-2j|\le m$, substituting~$u=\cos y$ and collecting equal frequencies gives
\begin{equation*}
 B_m(\cos y)=\sum_{|\ell|\le m}b_\ell e^{\ii\ell y}.
\end{equation*}
By orthogonality, the mean of~$e^{\ii\ell y}$ over a full period is zero for~$\ell\ne0$. Thus
\begin{equation*}
 \frac1{2\pi}\int_{-\pi}^{\pi}B_m(\cos y)\,\dd y
 =\sum_{|\ell|\le m}b_\ell\frac1{2\pi}\int_{-\pi}^{\pi}e^{\ii\ell y}\,\dd y=b_0\,.
\end{equation*}
The uniform approximation bound now gives
\begin{equation*}
 \abs{b_0-\frac1\pi}
 =\abs{\frac{1}{2\pi}\int_{-\pi}^\pi\bigl(B_m(\cos y)-(\cos y)_+\bigr)\,\dd y}
 \le m^{-1/2}\,.
\end{equation*}

For the finite average, assume~$p>\max\{m,s\}$. If~$0<|\ell|\le m$, then~$\ell\not\equiv0\pmod p$, so~$-\ell P$ is nonconstant. By~\eqref{eq:weyl},
\begin{equation*}
 \abs{\E_x e^{\ii\ell(\psi-\vartheta(x))}}
 =\abs{e^{\ii\ell\psi}\E_x\ep(-\ell P(x))}\le\mu_s(p)\,.
\end{equation*}
Averaging the trigonometric expansion term by term therefore gives
\begin{equation*}
 \abs{\E_x B_m\bigl(\cos(\psi-\vartheta(x))\bigr)-b_0}
 \le\mu_s(p)\sum_{0<|\ell|\le m}|b_\ell|\,.
\end{equation*}
Writing~$t_x=\cos(\psi-\vartheta(x))$, we obtain
\begin{align*}
 |\widehat f(P)|-\frac1\pi
 &\le \abs{\E_x\bigl((t_x)_+-B_m(t_x)\bigr)}
     +\abs{\E_x B_m(t_x)-b_0}+\abs{b_0-\frac1\pi}\\
 &\le 2m^{-1/2}+\mu_s(p)\sum_{0<|\ell|\le m}|b_\ell|\,.
\end{align*}
Since the~$b_\ell$ depend only on~$m$, this bound is uniform in~$f$, $P$, and~$\psi$. Define
\begin{equation*}
 \omega_s(p)=2\sup_{f,P}\bigl(|\widehat f(P)|-1/\pi\bigr)_+\,,
\end{equation*}
where~$0\le f\le1$ and~$1\le\deg P\le s$. Thus~$\omega_s(p)$ is independent of~$\eta$. For fixed~$m$, letting~$p\to\infty$ gives~$\limsup_{p\to\infty}\omega_s(p)\le4m^{-1/2}$. Letting~$m\to\infty$ now gives~$\omega_s(p)\to0$. Every nonzero normalized~$P$ is nonconstant, so
\begin{equation*}
 2|c_P|\le 2|\widehat f(P)|\le\frac2\pi+\omega_s(p)
 =\kappa+\omega_s(p)\qquad(0\ne P\in\mathcal S)\,.
\end{equation*}
This proves~\eqref{eq:harmonic}.\qed
\end{proof}

\section{Local Frequencies and the Four-Point Test}\label{app:local}

To prove Lemma~\ref{lem:graphs}, we need the following forms of the Balog--Szemer\'edi--Gowers theorem and the Pl\"unnecke--Ruzsa inequality from additive combinatorics.

\begin{lemma}[Balog--Szemer\'edi--Gowers, \cite{greentaoU3}]\label{lem:energy}
Let~$\Gamma$ be a finite set of size~$N>0$ in an abelian group, and let~$\mathsf{r}(t)=|\{(x,y)\in\Gamma^2\mid x-y=t\}|$. If~$\sum_t \mathsf{r}(t)^2\ge c_0 N^3$ for~$0<c_0\le 1$, then there exists~$A\subseteq\Gamma$ satisfying~$|A|\ge c_1 N$ and~$|A-A|\le C_1|A|$, where~$c_1,C_1>0$ depend only on~$c_0$.
\end{lemma}

For a subset~$A$ of an abelian group, we write~$mA$ for the $m$-fold sumset of~$A$ and set~$0A=\{0\}$.

\begin{lemma}[Pl\"unnecke--Ruzsa, {\cite{zhao}}]\label{lem:sum}
If~$A$ is finite and nonempty with~$|A-A|\le K|A|$, then~$|mA-\ell A|\le K^{m+\ell}|A|$ for all nonnegative integers~$m,\ell$.
\end{lemma}

\subsection{Proof of Lemma~\ref{lem:graphs}}

Call a pair~$(h,b)\in\F^2$ \emph{admissible} if some normalized polynomial~$P\in\F[x]$ of degree at most~$r$ satisfies
\begin{equation*}
 [x^r]P=b
 \qquad\text{and}\qquad
 \abs{\E_x f(x+h)\overline{g(x)}\ep(-P(x))}\ge\lambda\,.
\end{equation*}
This definition is equivalent to the one without the normalization requirement. Indeed, replacing any $P$ by $P-P(0)$ preserves both conditions, since $r\ge 1$ leaves $[x^r]P$ unchanged and the average changes only by a factor of modulus $1$. We say that a map~$\phi\colon\F\to\F$ \emph{covers}~$(h,b)$ if~$\phi(h)=b$. Our goal is to cover all admissible pairs outside at most~$\rho p$ exceptional shifts~$h$.

For each fixed~$h$, Lemma~\ref{lem:bessel} applied to~$x\mapsto f(x+h)\overline{g(x)}$ gives fewer than~$K_0=\lceil 2/\lambda^2\rceil$ possible normalized polynomials for sufficiently large~$p$. Each polynomial contributes only one value of~$b$, so there are at most~$K_0p$ admissible pairs in total.

We construct the maps sequentially. Initially all admissible pairs are uncovered. At the start of each round, let~$S$ be the set of shifts~$h$ for which at least one pair~$(h,b)$ remains uncovered. If~$|S|\le\rho p$, we stop and take~$D_0=S$. Otherwise, for each~$h\in S$, choose one uncovered pair~$(h,b_h)$ and a witnessing polynomial~$P_h$. Denote
\begin{equation*}
 \sigma_0=\frac{|S|}{p}>\rho,\qquad
 \Gamma=\{(h,b_h)\mid h\in S\}.
\end{equation*}
We will construct a map~$\phi$ with~$|\mathcal E_\phi|\le R$ that covers at least~$c'p$ points of~$\Gamma$, where~$c'>0$ and~$R$ are independent of the round and of~$p$. This will bound the number of rounds even if several pairs have the same first coordinate.

We first use the correlations to count quadruples in~$\Gamma^4$ with equal differences. For~$h\in S$, choose~$\omega_h\in\CC$ of absolute value~$1$ so that multiplying the average for~$P_h$ by~$\omega_h$ gives its absolute value. Set~$\omega_h=0$ and~$P_h=0$ for~$h\notin S$. Each of the~$|S|$ nonzero contributions is at least~$\lambda$, so averaging over all~$h\in\F$ gives
\begin{equation*}
 \sigma_0\lambda\le\E_{x,h}\omega_h f(x+h)\overline{g(x)}\ep(-P_h(x))\,.
\end{equation*}
Applying Cauchy--Schwarz in~$x$ and expanding the square over~$h_1,h_2\in\F$ gives
\begin{align*}
 (\sigma_0\lambda)^2
 &\le\E_x\abs{\E_h\omega_h f(x+h)\ep(-P_h(x))}^2\\
 &=\E_{x,h_1,h_2}\omega_{h_1}\overline{\omega_{h_2}}f(x+h_1)\overline{f(x+h_2)}
   \ep\bigl(P_{h_2}(x)-P_{h_1}(x)\bigr)\,.
\end{align*}
To separate the two factors involving~$f$ from the average over shifts, set~$y=x+h_2$, $h=h_2$ and~$t=h_1-h_2$. This substitution is bijective. Set
\begin{equation*}
 R_{h,t}(y)=(P_{h+t}-P_h)(y-h),~~\text{and}~~
 w_{h,t}=\omega_{h+t}\overline{\omega_h}\,.
\end{equation*}
Then
\begin{equation*}
 (\sigma_0\lambda)^2
 \le\E_{y,t}f(y+t)\overline{f(y)}\E_h w_{h,t}\ep\bigl(-R_{h,t}(y)\bigr)\,.
\end{equation*}
Since~$|f(y+t)\overline{f(y)}|\le 1$, an application of Cauchy--Schwarz in~$(y,t)$ followed by expansion of the square gives
\begin{align*}
 (\sigma_0\lambda)^4
 &\le\E_{y,t}\abs{\E_h w_{h,t}\ep\bigl(-R_{h,t}(y)\bigr)}^2\\
 &=\E_{t,h,h'}w_{h,t}\overline{w_{h',t}}
   \E_y\ep\bigl(R_{h',t}(y)-R_{h,t}(y)\bigr)\,.
\end{align*}
The term vanishes unless~$h,h+t,h',h'+t\in S$. For such shifts, translating a polynomial of degree at most~$r$ preserves its coefficient of~$y^r$, so
\begin{equation*}
 [y^r](R_{h',t}-R_{h,t})=(b_{h'+t}-b_{h'})-(b_{h+t}-b_h).
\end{equation*}
If this coefficient is nonzero, \eqref{eq:weyl} gives
\begin{equation*}
 \abs{\E_y\ep\bigl(R_{h',t}(y)-R_{h,t}(y)\bigr)}\le\mu_r(p)\,.
\end{equation*}

Let~$N$ denote the number of triples~$(t,h,h')\in\F^3$ such that~$h,h+t,h',h'+t\in S$ and~$b_{h+t}-b_h=b_{h'+t}-b_{h'}$. For these~$N$ triples, the summand has absolute value at most~$1$. For each of the remaining~$p^3-N$ triples, either the term vanishes or the coefficient of~$y^r$ is nonzero. Thus the triangle inequality gives
\begin{equation*}
 (\sigma_0\lambda)^4
 \le \frac{N+(p^3-N)\mu_r(p)}{p^3}
 \le \frac{N}{p^3}+\mu_r(p),
 \end{equation*}
so
\begin{equation*}
    N\ge\bigl((\sigma_0\lambda)^4-\mu_r(p)\bigr)p^3.
\end{equation*}
In the notation of Lemma~\ref{lem:energy}, the additive energy~$\sum_{\mathbf{u}}\mathsf r(\mathbf{u})^2$ counts the quadruples in~$\Gamma^4$ satisfying~$\mathbf{x}_1-\mathbf{x}_2=\mathbf{x}_3-\mathbf{x}_4$. These correspond bijectively to the triples counted by~$N$ via
\begin{equation*}
 (\mathbf{x}_1,\mathbf{x}_2,\mathbf{x}_3,\mathbf{x}_4)
 =\bigl((h+t,b_{h+t}),(h,b_h),(h'+t,b_{h'+t}),(h',b_{h'})\bigr).
\end{equation*}


Since $\sigma_0>\rho$ and~$\mu_r(p)\to0$, for sufficiently large~$p$, we have that~$\mu_r(p)\le(\rho\lambda)^4/2$. Thus
\begin{align*}
 \sum_{\mathbf{u}\in\F^2}\mathsf r(\mathbf{u})^2
 &=N\ge\bigl((\sigma_0\lambda)^4-\mu_r(p)\bigr)p^3\\
 &\ge\tfrac12(\rho\lambda)^4p^3
 \ge\tfrac12(\rho\lambda)^4|\Gamma|^3\,.
\end{align*}

Applying Lemma~\ref{lem:energy} with~$c_0=(\rho\lambda)^4/2$, we obtain a subset~$A\subseteq\Gamma$ such that
\begin{equation*}
 |A|\ge c_1|\Gamma|>c_1\rho p\quad\text{and}\quad |A-A|\le C_1|A|.
\end{equation*}
Set~$c'=c_1\rho$. Since~$\Gamma$ is a graph, the projection~$D$ of~$A$ onto the first coordinate satisfies~$|D|=|A|>c'p$. Now we already have the desired values~$\phi(h)=b_h$ for~$h\in D$. It remains to extend this partial map to all of~$\F$ while controlling its additive defect.

Choose~$T\subseteq\F$ maximal subject to the translates~$D+t$, $t\in T$, being pairwise disjoint. Disjointness gives~$|T||D|\le p$, so~$|T|\le 1/c'$. By maximality, for each~$x\in\F$, there is a~$t\in T$ such that~$(D+x)\cap(D+t)\ne\varnothing$. Thus~$d+x=d'+t$ for some~$d,d'\in D$, and hence~$x=d'-d+t$. The point
\begin{equation*}
 (d',b_{d'})-(d,b_d)+(t,0)
\end{equation*}
has first coordinate~$x$. Consequently the set
\begin{equation*}
 B=A\cup\bigcup_{t\in T}\bigl(A-A+(t,0)\bigr)
\end{equation*}
projects onto all of~$\F$. Keep~$\phi(h)=b_h$ on~$D$ and, for each~$h\notin D$, choose any~$\phi(h)$ with~$(h,\phi(h))\in B$. The graph of~$\phi$ lies in~$B$ and contains~$A$.

To bound the number of possible defects, let~$V=(B+B-B)\cap(\{0\}\times\F)$. For every~$x,y\in\F$,
\begin{equation*}
 (0,\delta\phi(x,y))=(x,\phi(x))+(y,\phi(y))-(x+y,\phi(x+y))\in V,
\end{equation*}
so~$|\mathcal E_\phi|\le |V|$. We can bound~$|V|$ by counting the sums in~$V+A$. Indeed, suppose~$\mathbf{v}_1+\mathbf{a}_1=\mathbf{v}_2+\mathbf{a}_2$ with~$\mathbf{v}_1,\mathbf{v}_2\in V$ and~$\mathbf{a}_1,\mathbf{a}_2\in A$. Both~$\mathbf{v}_1$ and~$\mathbf{v}_2$ have first coordinate zero, so~$\mathbf{a}_1$ and~$\mathbf{a}_2$ have the same first coordinate. Since~$A$ is a graph, this forces~$\mathbf{a}_1=\mathbf{a}_2$, and cancellation gives~$\mathbf{v}_1=\mathbf{v}_2$. Thus addition is injective on~$V\times A$, and
\begin{equation*}
 |V|\,|A|=|V+A|\le |B+B-B+A|.
\end{equation*}

In expanding~$B+B-B+A$, each of the three occurrences of~$B$ gives~$|T|+1$ choices, namely~$A$ or one of the translates~$A-A+(t,0)$. Hence the expansion is a union of at most~$(|T|+1)^3$ sets. Each is a translate of~$mA-\ell A$ with~$m+\ell\le 2+2+2+1=7$. Translation preserves cardinality, so Lemma~\ref{lem:sum} bounds the size of each set by~$C_1^{m+\ell}|A|\le C_1^7|A|$. Summing these bounds gives
\begin{equation*}
 |V|\,|A|\le |B+B-B+A|\le (|T|+1)^3 C_1^7|A|.
\end{equation*}
Dividing by~$|A|$ and using~$|T|\le 1/c'$, we obtain
\begin{equation*}
 |\mathcal E_\phi|\le |V|\le (|T|+1)^3 C_1^7
 \le R:=\left\lceil(\lfloor 1/c'\rfloor+1)^3 C_1^7\right\rceil.
\end{equation*}

Finally, every point of~$A$ was uncovered at the start of the round and is now covered by~$\phi$. Thus each round removes at least~$c'p$ pairs from the uncovered set. Since there were at most~$K_0p$ pairs initially, the number of rounds is at most~$K=\lceil K_0/c'\rceil$. At termination, $|D_0|=|S|\le\rho p$, and for every~$h\notin D_0$ each admissible pair~$(h,b)$ is covered by one of the chosen maps. Both~$K$ and~$R$ depend only on~$r,\lambda,\rho$, as required.\qed

\subsection{Proof of Lemma~\ref{lem:four}}

Throughout this proof, for notational convenience, we write \(C(x,y)\) for \(\delta\phi(x,y)\); explicitly,
\[
 C(x,y)=\delta\phi(x,y)=\phi(x)+\phi(y)-\phi(x+y).
\]
For any positive integer~$q$, by the definition of $C(x,y)$, we have
\begin{equation*}
 \sum_{\ell=0}^{q-1}C(x,z+\ell x)=q\phi(x)+\phi(z)-\phi(z+qx).
\end{equation*}
The two choices~$(x,z)=(x_1,x_3)$ and~$(x,z)=(x_2,x_4)$ yield the same last term, since $x_3+qx_1=x_4+qx_2$ by~\eqref{eq:four}. Taking the difference gives
\begin{equation*}
 Z=\sum_{\ell=0}^{q-1}\bigl(C(x_1,x_3+\ell x_1)-C(x_2,x_4+\ell x_2)\bigr).
\end{equation*}
Since~$|\mathcal E_\phi|\le R$, each of the~$q$ differences has at most~$R^2$ possible values. Hence~$Z$ takes at most~$R^{2q}$ values.

Next, assuming~$\Pr(Z=z)>\eta$ for some~$z\in\F$, we need to construct a function~$\Psi$ with a bounded number of values such that~$\phi-\Psi$ is additive. 
We first show that the number of values of~$D(x)=q\phi(x)-\phi(qx)$ is bounded independently of~$q$. Expanding~$\delta D$ gives
\begin{equation}\label{eq:defect}
 \delta D(x,y)=qC(x,y)-C(qx,qy).
\end{equation}
Thus~$\delta D$ takes at most~$R^2$ values. By averaging, fix~$(x_2,x_3)$ so that~$Z=z$ for more than~$\eta p$ choices of~$x=x_1$. Put~$w=x_3-qx_2$, so that~$x_4=qx+w$. For all these choices of~$x$,
\begin{align*}
 z+q\phi(x_2)-\phi(x_3)
 &=q\phi(x)-\phi(qx+w)\\
 &=D(x)+C(qx,w)-\phi(w).
\end{align*}
The left-hand side is fixed and~$C(qx,w)$ takes at most~$R$ values. Thus there is a set~$A\subseteq\F$ of size at least~$\eta p/R$ on which~$D$ is constant.

To pass from~$A$ to all of~$\F$, choose a maximal family of pairwise disjoint translates~$A+t$ with~$t\in T$, as in the proof of Lemma~\ref{lem:graphs}. Then~$| T|\le p/|A|\le R/\eta$. By maximality, every~$A+x$ meets some~$A+t$, so~$x+b=t+a$ for some~$a,b\in A$. Since~$D(a)=D(b)$, we obtain
\begin{align*}
 D(x)&=D(x+b)-D(b)+\delta D(x,b)\\
     &=D(t+a)-D(a)+\delta D(x,b)\\
     &=D(t)+\delta D(x,b)-\delta D(t,a).
\end{align*}
The first term has at most~$| T|$ possible values and each of the other two has at most~$R^2$. Consequently,
\begin{equation*}
 |\operatorname{im}D|\le | T|(R^2)^2\le R^5/\eta.
\end{equation*}
Set~$K=\lceil R^5/\eta\rceil$ and~$m=R+K$.

To construct~$\Psi$, we replace the coefficient~$q$ in~\eqref{eq:defect} by an indeterminate~$X$ and lift the values of~$C$ and~$D$ to polynomials in~$X$. We appropriately choose~$q$ such that evaluation at~$X=q$ preserves the rank of every system that can arise.

Each instance of~\eqref{eq:defect} involves two values of~$C$ and three of~$D$. Let~$\mathcal M(X)$ be the matrix over~$\mathbb Z[X]$ whose rows are the coefficient vectors of the linear equations
\begin{equation*}
 Xc_a-c_{a'}-d_b-d_{b'}+d_{b''}=0
 \qquad(a,a'\in[R],\ b,b',b''\in[K])
\end{equation*}
in the coordinates~$c_1,\ldots,c_R,d_1,\ldots,d_K$. Each nonzero minor has finitely many integer roots. Choose a positive integer~$q$ avoiding the roots of all these minors, and take~$p$ larger than the absolute values of their evaluations at~$q$. Both~$q$ and the lower bound on~$p$ depend only on~$R$ and~$\eta$.

For any matrix~$M(X)$ obtained by selecting rows of~$\mathcal M(X)$, possibly with repetitions, and reducing modulo~$p$, we have
\begin{equation*}
 \operatorname{rank}_{\F}M(q)=\operatorname{rank}_{\F(X)}M(X).
\end{equation*}
Indeed, a zero minor remains zero under evaluation. A nonzero minor cannot use a row twice, so up to sign it is the reduction of a nonzero minor of~$\mathcal M(X)$. By the choice of~$q$ and~$p$, it remains nonzero at~$X=q$. Thus the largest order of a nonzero minor is unchanged.

For this choice of~$q$, list the values of~$C$ and~$D$ as~$c_1,\ldots,c_R$ and~$d_1,\ldots,d_K$, respectively, filling unused positions arbitrarily. Let~$i\colon\F^2\to[R]$ and~$j\colon\F\to[K]$ record their positions, so that
\begin{equation*}
 C(x,y)=c_{i(x,y)}~~\text{and}~~ D(x)=d_{j(x)}.
\end{equation*}
For each~$(x,y)\in\F^2$, take the row of~$\mathcal M(X)$ indexed by
\begin{equation*}
 \bigl(i(x,y),i(qx,qy),j(x),j(y),j(x+y)\bigr).
\end{equation*}
These rows form~$M(X)$ after reduction modulo~$p$. The index~$i(qx,qy)$ stays fixed as~$X$ varies. For~$\mathbf{v}_0=(c_1,\ldots,c_R,d_1,\ldots,d_K)^{\mathsf T}$, equation~\eqref{eq:defect} gives
\begin{equation*}
 (M(X)\mathbf{v}_0)_{(x,y)}
 =X C(x,y)-C(qx,qy)-\delta D(x,y)=(X-q)C(x,y).
\end{equation*}
Hence~$M(q)\mathbf{v}_0=0$.

Let~$s$ be the common rank. In the row for~$(x,y)$, the coefficient of~$c_{i(x,y)}$ is either~$X$ or~$X-1$. Thus~$M(X)$ is nonzero and has~$m$ columns, so~$1\le s\le m$. Since~$M(q)$ has rank~$s$, we can select~$s$ rows and~$s$ columns forming a submatrix~$A(X)$ with~$\det A(q)\ne0$. After moving these columns to the front, write the selected rows as~$[A(X)\ B(X)]$ and split~$\mathbf{v}_0$ accordingly into~$\mathbf{u}_0$ and~$\mathbf{w}_0$. Fixing the last~$m-s$ coordinates at~$\mathbf{w}_0$ gives
\begin{equation*}
 A(X)\mathbf{u}(X)=-B(X)\mathbf{w}_0=:\mathbf{b}(X),
\end{equation*}
where each entry of~$\mathbf{b}(X)$ is a constant linear combination of entries of~$B(X)$ and hence has degree at most one.

Replacing any column of~$A(X)$ by~$\mathbf{b}(X)$ leaves all entries of degree at most one. The determinant is a sum of products of~$s$ such entries and thus has degree at most~$s$. Cramer's rule therefore expresses each entry of~$\mathbf{u}(X)$ as a polynomial of degree at most~$s$ divided by~$\det A(X)$. At~$X=q$, invertibility of~$A(q)$ gives~$\mathbf{u}(q)=\mathbf{u}_0$. Combine~$\mathbf{u}(X)$ and~$\mathbf{w}_0$ in the original coordinate order to obtain~$\mathbf{v}(X)$. The selected rows span the row space over~$\F(X)$, so~$M(X)\mathbf{v}(X)=0$. By clearing denominators, we set
\begin{equation*}
 \widetilde{\mathbf{v}}(X)=\frac{\det A(X)}{\det A(q)}\,\mathbf{v}(X)
\end{equation*}
to give a polynomial solution of degree at most~$s\le m$ with~$\widetilde{\mathbf{v}}(q)=\mathbf{v}_0$.

Keeping the same indices, set
\begin{equation*}
 C_X(x,y)=\widetilde v_{i(x,y)}(X),\qquad
 D_X(x)=\widetilde v_{R+j(x)}(X).
\end{equation*}
Thus~$D_X$ takes at most~$K$ polynomial values, all among the last~$K$ entries of~$\widetilde{\mathbf{v}}(X)$. By the row equations and~$\widetilde{\mathbf{v}}(q)=\mathbf{v}_0$,
\begin{equation*}
 X C_X(x,y)-C_X(qx,qy)=\delta D_X(x,y),\qquad
 C_X|_{X=q}=C,\qquad D_X|_{X=q}=D.
\end{equation*}
Expand
\begin{equation*}
 C_X(x,y)=\sum_{k=0}^m C_k(x,y)X^k,\qquad
 D_X(x)=\sum_{k=0}^m D_k(x)X^k.
\end{equation*}
Evaluating~$C_X$ at~$X=q$ gives~$C=\sum_{k=0}^m q^k C_k$. Setting~$\Psi=\sum_{k=0}^m q^k\Psi_k$ and using linearity gives
\begin{equation*}
 \delta\Psi=\sum_{k=0}^m q^k\delta\Psi_k.
\end{equation*}
Thus if~$\delta\Psi_k=C_k$ for every~$k$, then~$\delta\Psi=C$ as required.  
We proceed by descending induction. Comparing coefficients of~$X^{m+1}$ gives~$C_m=0$, so take~$\Psi_m=0$. For~$1\le k\le m$, the coefficient of~$X^k$ gives
\begin{equation*}
 C_{k-1}(x,y)=\delta D_k(x,y)+C_k(qx,qy).
\end{equation*}
If~$C_k=\delta\Psi_k$, then~$C_k(qx,qy)=\Psi_k(qx)+\Psi_k(qy)-\Psi_k(q(x+y))$. Then
\begin{align*}
    C_{k-1}(x,y)&=\delta D_k(x,y)+C_k(qx,qy)\\
                &=D_k(x)+D_k(y)-D_k(x+y)+\Psi_k(qx)+\Psi_k(qy)-\Psi_k(q(x+y))\\
                &=(D_k(x)+\Psi_k(qx))+(D_k(y)+\Psi_k(qy))\\
                &\quad{}-(D_k(x+y)+\Psi_k(q(x+y))).
\end{align*}
Hence~$\Psi_{k-1}(x)=D_k(x)+\Psi_k(qx)$ satisfies~$\delta\Psi_{k-1}=C_{k-1}$.

Iterating the recursion gives
\begin{equation*}
 \Psi_k(x)=\sum_{t=0}^{m-1-k}D_{k+1+t}(q^t x)
 \qquad(0\le k<m).
\end{equation*}
Since~$D_r(q^t x)=[X^r]D_X(q^t x)$, all these sums can be read from the same~$m$-tuple of polynomials
\begin{equation*}
 \bigl(D_X(x),D_X(qx),\ldots,D_X(q^{m-1}x)\bigr).
\end{equation*}
Thus the tuple determines~$\Psi(x)$, and each entry has at most~$K$ choices. Hence~$|\operatorname{im}\Psi|\le K^m$. Finally, $\delta(\phi-\Psi)=0$ implies~$\phi(x)-\Psi(x)=ax$ with~$a=\phi(1)-\Psi(1)$, since~$1$ generates the additive group of~$\F$. The graph of~$\phi$ is therefore covered by the lines~$y=ax+b$ with~$b\in\operatorname{im}\Psi$, and we can take~$L_1=K^m$.\qed

\clearpage
\section{Projections and Conditional Distributions}\label{app:fiber}
\begin{proof}[Lemma~\ref{lem:fiber}]
Fix~$\mathbf{z}\in\F^J$. If~$J=\varnothing$, set~$P_{\mathbf{z}}=0$. Otherwise, let~$P_{\mathbf{z}}$ be the Lagrange interpolant
\begin{equation*}
 P_{\mathbf{z}}(T)=\sum_{i\in J}z_i\prod_{\ell\in J\setminus\{i\}}
                   \frac{T-\alpha_\ell}{\alpha_i-\alpha_\ell}\,.
\end{equation*}
Then~$P_{\mathbf{z}}(\alpha_i)=z_i$ for all~$i\in J$ and~$\deg P_{\mathbf{z}}\le j-1\le t-2$. Thus~$\mathbf{X}=\ev(P_{\mathbf{z}})\in C$ satisfies~$\mathbf{X}|_J=\mathbf{z}$.

A polynomial~$P\in\PP_{t-2}$ satisfies the same conditions on~$J$ if and only if~$P-P_{\mathbf{z}}$ vanishes on~$\{\alpha_i\mid i\in J\}$. Since the evaluation points are distinct, this holds if and only if~$M_J\mid(P-P_{\mathbf{z}})$. Writing~$P=P_{\mathbf{z}}+M_JR$ and comparing degrees gives~$\deg R\le t-j-2$. Conversely, every~$R\in\PP_{t-j-2}$ yields a codeword~$\mathbf{X}=\ev(P_{\mathbf{z}}+M_JR)\in C$ satisfying~$\mathbf{X}|_J=\mathbf{z}$. Thus the set of polynomials in~$\PP_{t-2}$ satisfying these conditions is exactly
\begin{equation*}
 \{P_{\mathbf{z}}+M_JR\mid R\in\PP_{t-j-2}\}\,.
\end{equation*}
Since the map~$R\mapsto P_{\mathbf{z}}+M_JR$ is injective, this set has size $|\PP_{t-j-2}|=p^{t-j-1}$. Since~$|\PP_{t-2}|=p^{t-1}$, we have~$\Pr(\mathbf{X}|_J=\mathbf{z})=p^{t-j-1}/p^{t-1}=p^{-j}$ for every~$\mathbf{z}\in\F^J$. Thus~$\mathbf{X}|_J$ is uniform on~$\F^J$.

Conditioned on~$\mathbf{X}|_J=\mathbf{z}$, the uniform choice of a polynomial in~$\{P_{\mathbf{z}}+M_JR\mid R\in\PP_{t-j-2}\}$ corresponds to a uniform choice of~$R\in\PP_{t-j-2}$. Evaluating~$P_{\mathbf{z}}+M_JR$ at~$\alpha_i$ for~$i\in[n]\setminus J$ gives~\eqref{eq:fiber}. If~$j=t-1$, then~$\PP_{t-j-2}=\PP_{-1}=\{0\}$, so~$R=0$ and the conditional distribution is a point mass at~$(P_{\mathbf{z}}(\alpha_i))_{i\notin J}$.

Suppose now that~$j<t-1$. Since~$M_J(\alpha_i)\ne0$ for~$i\notin J$, the set
\begin{equation*}
 \bigl\{\mathbf{X}|_{[n]\setminus J}\mid \mathbf{X}\in C,\ \mathbf{X}|_J=\mathbf{z}\bigr\}
\end{equation*}
is the image of the~$(t-j-1)$-dimensional evaluation code on~$\boldsymbol{\alpha}|_{[n]\setminus J}$ under an invertible affine map.\qed
\end{proof}

\end{document}